\documentclass{aa}  

\usepackage[T1]{fontenc}
\usepackage{amsmath}	
\usepackage{soul}
\usepackage{xspace}
\usepackage{gensymb}
\usepackage{bm}	
\usepackage{graphicx}
\usepackage{newtxtext}
\usepackage[smallerops,cmbraces]{newtxmath}
\usepackage[table]{xcolor}
\usepackage{newtxtext,newtxmath}
\usepackage{rotating}
\usepackage{adjustbox}
\usepackage{multicol}
\usepackage{multirow}

\usepackage{natbib}

\definecolor{xlinkcolor}{cmyk}{1,1,0,0}

\newcommand{\txt}[1]{\mathrm{#1}} 
\newcommand{\properquote}[1]{“#1”}
\newcommand{\magpath}{\textsc{Magneticum Pathfinder}}
\newcommand{\Bf}{\textsc{Box4}\xspace}
\newcommand{\subfind}{\textsc{SUBFIND}\xspace}
\newcommand{\skirt}{\textsc{Skirt}}
\newcommand{\geckos}{GECKOS}

\usepackage[
  bookmarks=true,         
  pdfnewwindow=true,     
  colorlinks=true,     
  linkcolor=xlinkcolor, 
  citecolor=xlinkcolor, 
  filecolor=xlinkcolor, 
  urlcolor=xlinkcolor,  
  final=true,
]{hyperref}
\usepackage{soul}

\usepackage[normalem]{ulem} 
\usepackage{xeCJK}

\usepackage{etoolbox}
\usepackage{pgf} 
\definecolor{high}{HTML}{0084a1}
\definecolor{low}{HTML}{bfe0e8}
\newcommand*{\opacity}{90}
\newcommand*{\minval}{0}
\newcommand*{\maxval}{0}
\newcommand{\gradient}[1]{

\ifdimcomp{#1pt}{>}{\maxval pt}{#1}{
\ifdimcomp{#1pt}{<}{\minval pt}{#1}{
\pgfmathparse{int(round(100*(#1/(\maxval-\minval))-(\minval*(100/(\maxval-\minval)))))}
\xdef\tempa{\pgfmathresult}
\cellcolor{high!\tempa!low!\opacity}#1}}}

\begin{document}

\title{The \geckos\ survey: The Stars We Made Along the Way --\\
Star Formation Histories of Milky Way Analogues
from the \textsc{Magneticum} Cosmological Simulations}
\titlerunning{The \geckos\ survey: The Stars We Made Along the Way}

\author{
    Silvio A. Fortun\'e\inst{\ref{inst:usm}}\thanks{E-mail: sfortune@usm.lmu.de}
    \and 
    Jesse van de Sande\inst{\ref{inst:unsw}}
    \and 
    Lucas C. Kimmig\inst{\ref{inst:usm},\ref{inst:nott}}
    \and 
    Rhea-Silvia Remus\inst{\ref{inst:usm},\ref{inst:swin}}
    \and \\
    Lucas M. Valenzuela\inst{\ref{inst:usm},\ref{inst:anu}}
    \and 
    Ortwin Gerhard\inst{\ref{inst:mpe}}
    \and 
    Scott M. Croom \inst{\ref{inst:usyd}}
    \and 
    A. Fraser-McKelvie\inst{\ref{inst:eso}}
    \and 
    Deanne Fisher\inst{\ref{inst:swin}}
    \and \\
    Matthew Frosst\inst{\ref{inst:icrar}}
    \and 
    Anilkumar Mailvaganam\inst{\ref{inst:macsmp},\ref{inst:macqas}}
    \and 
    Francesca Pinna\inst{\ref{inst:iac},\ref{inst:ull}}
    \and 
    Glenn van de Ven\inst{\ref{inst:vienna}}
    \and \\
    Zixian Wang (王梓先)\inst{\ref{inst:uutah}}
    \and 
     Joaquín Hernández-Yévenes\inst{\ref{inst:swin}}
    \and
    Andreas Burkert\inst{\ref{inst:usm}}
}
\authorrunning{Silvio A. Fortun\'e et al.}

\institute{
    Universitäts-Sternwarte, Fakultät für Physik, Ludwig-Maximilians-Universität München, Scheinerstr. 1, 81679 München, Germany\label{inst:usm}
    \and 
    School of Physics, University of New South Wales, Sydney, NSW 2052, Australia\label{inst:unsw}
    \and 
    School of Physics and Astronomy, University of Nottingham, University Park, Nottingham NG7 2RD, UK\label{inst:nott}
    \and
    Centre for Astrophysics and Supercomputing, Swinburne University of Technology, Hawthorn VIC 3122, Australia\label{inst:swin}
    \and
    Research School of Astronomy and Astrophysics, Australian National University, Cotter Road, Weston Creek ACT 2611, Australia\label{inst:anu}
    \and
    Max Planck Institute for Extraterrestrial Physics, PO Box 1312, Giessenbachstr., 85741 Garching, Germany\label{inst:mpe}
    \and
    Sydney Institute for Astronomy (SIfA), School of Physics, University of Sydney, NSW 2006, Australia\label{inst:usyd}
    \and
    European Southern Observatory, Karl-Schwarzschild-Straße 2, Garching, 85748, Germany\label{inst:eso}
    \and
    International Centre for Radio Astronomy Research (ICRAR), University of Western Australia, Crawley, WA 6009, Australia\label{inst:icrar}
    \and
    School of Mathematical and Physical Sciences, Macquarie University, NSW 2109, Australia\label{inst:macsmp}
    \and
    Macquarie University Astrophysics and Space Technologies Research Centre, Sydney, NSW 2109, Australia\label{inst:macqas}
    \and
    Instituto de Astrof\'isica de Canarias, calle Vía L\'actea s/n, E-38205 La Laguna, Tenerife, Spain\label{inst:iac}
    \and
    Departamento de Astrof\'isica, Universidad de La Laguna, Avenida Astrof\'isico Francisco S\'anchez s/n, E-38206 La Laguna, Spain\label{inst:ull}
    \and
    Department of Astrophysics, University of Vienna, Türkenschanzstraße 17, 1180 Vienna, Austria\label{inst:vienna}
    \and
    Department of Physics \& Astronomy, University of Utah, 270 South 1400 East, Salt Lake City, 84112, UT, USA\label{inst:uutah}
}

\date{Received XXX / Accepted YYY}

\abstract
{
The emergence of a star formation main sequence (SFMS) across cosmic time suggests that galaxies grow in quasi-equilibrium until they quench. 
Recent work, however, points to a more episodic picture, in which galaxies cycle between star-forming and quiescent phases. 
We trace the mass assembly of 120 Milky Way-like galaxies from the highest-resolution box of the Magneticum Pathfinder simulations.
These galaxies are selected to match the \geckos\ survey in stellar mass  $10.3 \leq \txt{log}(M_*/\txt{M_\odot}) \leq 11.1 $ and star formation rates (SFRs) at redshift $z \approx 0$.
We find that the merger histories of these galaxies largely determine where they sit relative to the SFMS today.
Galaxies on the SFMS have had no major mergers and few minor mergers in the last 4~Gyr, while galaxies above it likely accreted a gas-rich major merger within the last 2~Gyr. Galaxies without major mergers at $z > 2$ tend instead to form rapidly and quench permanently.
However, about two thirds of the sample has undergone rejuvenation cycles and  grow faster than those evolving along the SFMS until $z \approx 1$. 
The mass assembly history also shapes galaxy sizes as galaxies that maintain a constant but low SFR become the largest star-forming galaxies at $z \approx 0$, with half-mass and half-light radii $\txt{R}_\txt{1/2} \geq 4$~kpc.
In contrast, episodic star formation as well as a growth along the SFMS produce more compact galaxies. This effect is strongest in the half-light radii of galaxies above the SFMS. These results highlight the need for complex star formation history models for Milky Way-like galaxies.
}

\maketitle

\section{Introduction}\label{sec:introduction}

The Milky Way plays a key role in our effort to understand galaxy evolution in the Universe. Similar to how the Sun serves as our primary reference star, the Milky Way provides a unique perspective on galaxies from the inside, allowing us to observe sub-galactic-scale processes such as the orbit of gas clouds around Sgr A* \citep[][]{gillesen:2012}, the evolution of stars from birth to death, and measure the 6D phase-space information of individual stars using surveys such as Gaia and GALAH surveys \citep[e.g.,][]{antoja:2018,bland-hawthorne:2019,hunt:2019,antoja:2023}, as well as metallicities using APOGEE \citep[e.g.,][]{hayden:2014}. This detailed knowledge of individual stars and their properties has enabled us to obtain a unique insight into our own Galaxy's formation history. We know that the Milky Way had a major merger at about 8-11 Gyrs ago \citep{belokurov:2018,helmi:2018,xiang:2022}, that this event was preceded by a starburst \citep[e.g.,][]{snaith:2015} resulting in a significant amount of old stars, i.e. an estimated mass of about $M_*\approx10^9\txt{M_\odot}$ at $z=3-4$ \citep[e.g.,][]{costantin:2023,tan:2024}, and a rather low star formation rate ever since \citep[e.g.,][]{haywood:2016}. Whether our Milky Way follows a common formation pathway or an unusual evolution scenario remains unclear, as we cannot observe other galaxies in such unprecedented detail and current methods on measuring star formation history is limited by degeneracies and uncertainties \citep{wangzixian:2024}.   
However, understanding how the Milky Way can or can not be compared to other galaxies in more detail is extremely important if we want to extrapolate knowledge from the Milky Way to external galaxies and the cosmic growth of structures.

By comparing the Milky Way to other galaxies, we can link insights from internal processes to global galaxy properties and better understand the mechanisms driving galaxy formation. One such survey that connects the Milky Way to other galaxies is the \geckos\ survey, a observational campaign with the Very Large Telescope (VLT) Multi-Unit Spectroscopic Explorer (MUSE) targeting edge-on disk galaxies that resemble the Milky Way in surface brightness (and stellar mass) and that show no signs of ongoing merger events \citep[see][for more details]{vandesande:2024}.
The \geckos\ survey consists of 36 nearby edge-on disk galaxies within a mass range of $10^{10.3} \txt{M_\odot} \leq M_* \leq 10^{11.1} \txt{M_\odot}$ and star formation rates (SFR) of $10^{-1.6} \txt{M_\odot}\txt{yr}^{-1} \leq \txt{SFR} \leq 10^{1.4} \txt{M_\odot}\txt{yr}^{-1}$ \citep{vandesande:2024}.
\geckos\ offers an observational approach towards an external edge-on view by proxy on the Milky Way, which allows us to place the Milky Way in the context of other well-known galaxy scaling relations and the various formation pathways that have established them.

Galaxy scaling relations help to constrain the processes that shape galaxies through cosmic time, and include, among others, the so-called star formation main sequence \citep[e.g.,][]{noeske:2007,santini:2017,pearson:2018,popesso:2019,leslie:2020}, the stellar size--mass relation \citep[e.g.,][]{vanderwel:2014,lange:2015,vanderwel:2024}, the stellar mass-metallicity relation \citep[e.g.,][]{tremonti:2004,gallazzi:2005}, and the angular-momentum--mass relation \citep[e.g.,][]{fall:1983,romanowsky:2012,fall:2013,obreschkow:2014}. 
The consistent appearance of these scaling relations across redshifts suggests a picture of evolution along them until either a disruptive event occurs, such as a major merger \citep[e.g.,][]{gomez-guijarro:2022} or stripping by a hot cluster medium \citep[e.g.,][]{gunn:1972,poggianti:1999,abramson:2011}, a critical threshold is reached such as a halo mass of $\txt{M}_\txt{vir} > 10^{12} \ \txt{M}_\odot $ \citep{dekel:2006}, or feedback is triggered, for example by the supermassive black hole \citep{croom:2005,kormendy:2013}.

All these events are known to be responsible for suppressing star formation and ultimately leading to quenching, though recent studies have provided evidence that rejuvenation after such a quenching event is much more common in (field) galaxies than previously assumed, both from simulations \citep{fortune:2025,remus:2025} and observations \citep{munozlopez:2025}. 
In fact, from a simple toy model \citet{kimmig:2026} show that a Milky Way-mass galaxy, if a progenitor of a stellar mass of about $10^9\txt{M_\odot}$ at $z=4$ is assumed following observations for example by \citet{tan:2024} and \citet{xiang:2025}, cannot have been forming stars on the main sequence for its whole life but rather must have had a period of quiescence. 
In fact, \citet{kimmig:2026} show with a simple toy model that a Milky Way-mass galaxy cannot have been forming stars on the main sequence for its whole life but rather must have had a period of quiescence, if a progenitor of a stellar mass of about $10^9\txt{M_\odot}$ at $z=4$ is assumed following observations, for example by \citet{tan:2024} and \citet{xiang:2025}. 
This is supported by observations from, for example \citet{haywood:2016}, \citet{snaith:2015}, and \citet{khoperskov:2025}, who find that the Milky Way had a phase of relative quiescence at about 7-9Gyrs ago, and similarly low star formation rates are also reported for the Andromeda galaxy \citep[e.g.,][]{williams:2017}. 

While time evolution of the scaling relations can be derived from observations using models, an explicit study of realistic evolution scenarios requires simulations.
From the different types of simulations, cosmological hydrodynamical simulations are especially well-suited to test our understanding of the overall picture of galaxy evolution on a statistical level and can therefore be used to study the connection between galaxy evolution and scaling relations \citep[e.g.,][]{dolag:2025}. Since they enable us to explicitly trace individual galaxies in organically evolving cosmological environments \citep{vogelsberger:2020}, it has been possible to employ them to predict the formation pathways of Milky Way-like galaxies as well. This comes at the cost of limited resolution and reliance on subgrid models for processes below said limit \citep[see review by][]{valentini:2025}.
\citet[]{savelli:2025} used the TNG100 and EAGLE simulations to investigate the evolution of Milky Way analogues (MWA) with respect to stellar mass and SFR, highlighting the significant scatter in both properties when translating to and from the distributions at redshifts $z\approx 0 $ and $z\approx 0.3$, and \citet{sotillo:2022} used TNG50 to test the survival likelihood of Milky Way-like galaxy to merger events.

In this work, we select a sample of galaxies from the \magpath\ hydrodynamical simulations in the same range of stellar masses and SFRs as the \geckos\ survey, to study the formation pathways of Milky Way-like galaxies, and to analyse how trends of star formation rate (SFR) at $z\approx 0$ imply evolution pathways with regard to mass assembly and galactic structure evolution. This will provide informed assumptions for the star formation histories (SFHs) of the \geckos\ galaxies.
\begin{figure*}
  \begin{center}
    \includegraphics[width=.99\textwidth]{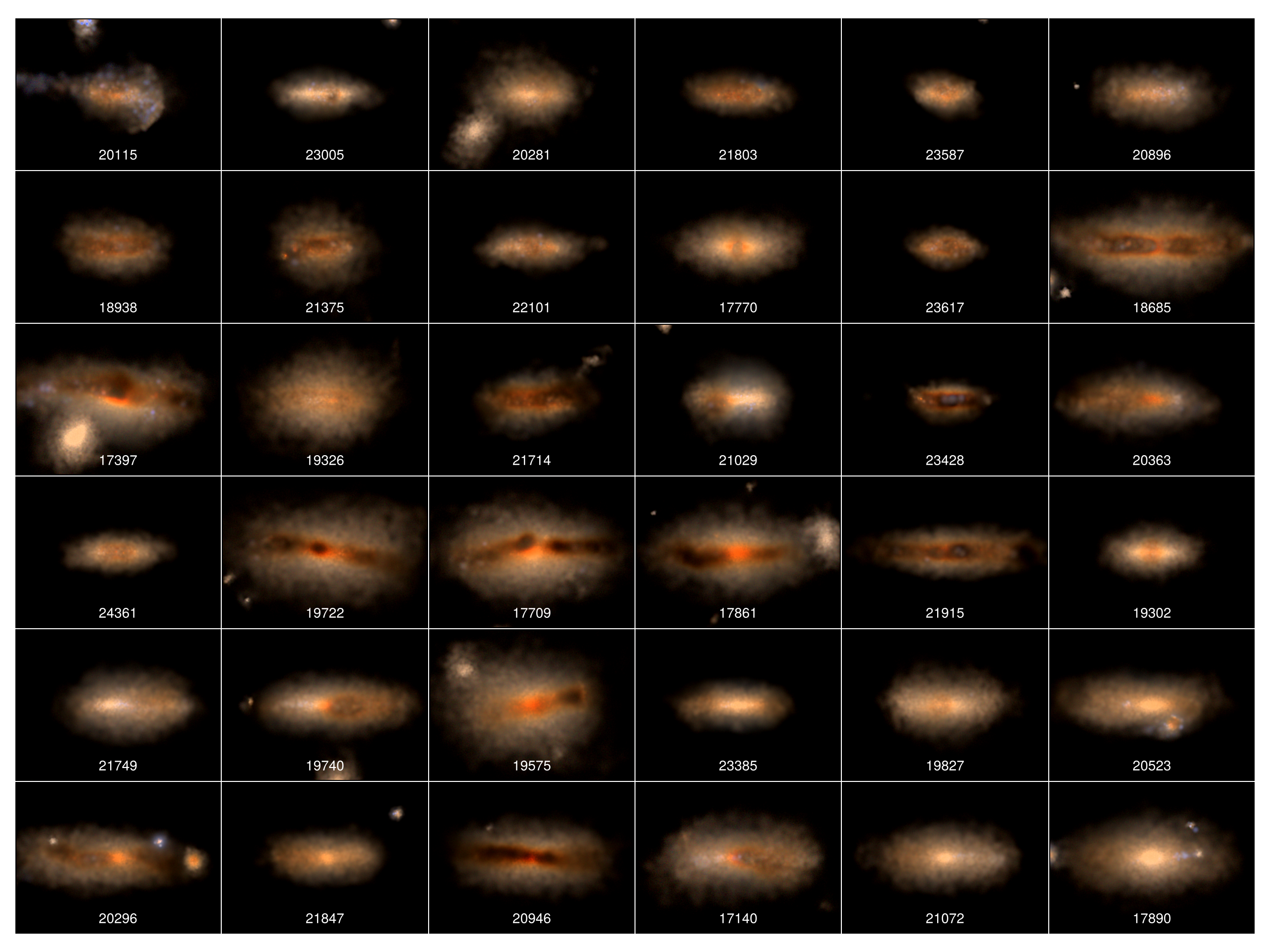}
    \caption{
    Mock observations of a sub-sample of the \geckos\ comparison sample of \magpath\ galaxies produced with the code \skirt\ from the $g$, $r$, and $i$ bands. The same visualisation settings are chosen for all images, with an image width of 64 kpc and height of 47 kpc.
    Light from the stellar component is traced and obscured by dust derived from cold gas particles along the line of sight.
    The order of galaxies is from the highest (top-left) to the lowest star formation rates (bottom-right).
    }
    {\label{fig:mockobs}}
    \end{center}
\end{figure*}

The paper is structured as follows:
In \autoref{sec:data} we introduce the \magpath\ simulations and provide a short introduction to the \geckos\ observations. 
We then proceed to describe in \autoref{sec:classifications} how we divide the simulated galaxies into sub-samples according to their SFRs at $z\approx 0$ and their SFHs.
In \autoref{sec:assembly} we show the formation and evolution pathways of these sub-samples and lastly discuss in \autoref{sec:masssizerelation} the structural evolution of the sub-samples with respect to the galactic size--mass relation. We summarise our findings in \autoref{sec:conclusion}.

\section{Simulations and Observations}\label{sec:data}

\subsection{The Magneticum Simulations}
The \magpath\ simulations currently cover several orders of magnitude in resolution and box volume. To date, they are the largest self-consistent cosmological hydrodynamical simulation suite in terms of both resolution coverage and maximum box volume \citep[\texttt{http://www.magneticum.org/}]{dolag:2025}.
All simulations are performed with a WMAP 7-year based cosmology \citep{komatsu:2011}, with cosmological parameters chosen as $\Omega_\txt{m} = 0.272$, $f_\txt{baryon} = 0.168$, $\Lambda = 0.728$ and $h = 0.704$, using a modified version of the smoothed particle hydrodynamics (SPH) code GADGET-2 \citep[][]{springel:2005a} with updates regarding the SPH kernel and treatment of viscosity \citep[][]{dolag:2005,beck:2016,donnert:2013}, and updated physics as described in detail by \citet{dolag:2025}.

For this work, we use the simulation volume \Bf\ with a side length of ${\sim}68$~Mpc on the ultra-high resolution level, which means a particle resolution of
$m_\txt{dm} = 3.6\times 10^7 h^{-1}\txt{M_\odot}$ and $m_\txt{gas} = 7.3\times 10^6 h^{-1}\txt{M_\odot}$ and softening lengths of $\epsilon_\txt{dm/gas} = 1.4 h^{-1}\,\txt{kpc}$ and $\epsilon_\txt{*} = 0.7 h^{-1}\,\txt{kpc}$. Since every gas particle can spawn up to four stellar particles, the effective stellar particle resolution is $m_* \approx 1.8\times 10^6 h^{-1}\txt{M_\odot}$. As gas particles are not fully consumed upon forming a star particle, it accounts for the more typical process of giant molecular clouds to partially outlive star formation and absorb momentum and chemical enrichment from stellar feedback \citep[e.g.,][]{chevance:2023}. Specifically, a gas particle can form stars at its current metallicity, then be further enriched and ejected by the stellar feedback and potentially return to resume star formation later. This implementation is unique to the \magpath\ simulations, and it makes them especially suited to study baryon-cycle dependent behaviour, as is the scope of this work.

\Bf\ has been demonstrated to successfully reproduce many 
critical galaxy properties in previous works, for example with respect to galaxy scaling relations across different redshifts \citep[e.g.,][]{teklu:2017,dolag:2025}, the angular momentum properties \citep{teklu:2015}, the in-situ fractions and radial density profiles \citep{remus:2017,remus:2022}, the size--mass relation \citep{remus:2017, schulze:2018, dolag:2025}, galaxy kinematical properties \citep{schulze:2018,vdsande:2019,valenzuela:2024}, and the galaxy metallicities \citep{forbes:2018,kudritzki:2021}. Most importantly for this work, \Bf\ has been shown to capture the star formation properties through cosmic time \citep{teklu:2023}, and has been used to predict the quenching and rejuvenation cycles of galaxies \citep{fortune:2025}, which are a core part of the work presented here.

\subsection{The Galaxy Sample}
The resolution in \Bf\ of the \magpath\ simulations is high enough to resolve the corresponding mass range of $10^{10.3}\txt{M_\odot} \leq M_* \leq 10^{11.1}\txt{M_\odot}$ and confidently capture galaxy properties \citep[see][]{dolag:2025}. We identify galaxies in the simulation using the baryonic version of \subfind\ \citep[][based on \citet{springel:2001}]{dolag:2009}. As we want to study Milky Way-like galaxies, we restrict our galaxy sample to those galaxies located at the centres of their dark matter halos and are not satellites of a larger halo. 
Finally, we select only galaxies with a star formation rate larger than $\txt{SFR}>0.025\ \txt{M_\odot}\txt{yr}^{-1}$. With this limit, we include galaxies with slightly lower values than \geckos\ but exclude galaxies that are completely quenched.
In this mass range, the latter would be either ellipticals or environmentally quenched by galaxy clusters and therefore unsuitable for comparison with the \geckos\ sample and the Milky Way.
Due to resolution limits, galaxies below have $\txt{SFR}= 0\ \txt{M_\odot}\txt{yr}^{-1}$.
With these three selection criteria, we have a comparison sample to the \geckos\ galaxies that consists of 120 galaxies that we can also successfully trace back through time, as they are a subsample of the galaxies studied by \citet{fortune:2025}.

\autoref{fig:mockobs} shows a subset of 36 \magpath\ galaxies included in the analysis for this work, viewed edge-on and visualised using the \skirt\ code \citep[]{guedes:2011,camps:2020:baes} to create composite $g$, $r$, and $i$ band mock observations using Lupton asinh scaling. Prior to scaling, we enhanced the g band by a factor of 1.7 and the r band by a factor of 1.1.
The sample contains galaxies ranging from gas-rich unperturbed disks with prominent dust lanes derived from the gas using \skirt\ to gas-poor galaxies, similar to what is observed for the \geckos\ galaxies.  
In \autoref{fig:mockobs}, the galaxies are ordered according to their star formation rates, from the largest rates in the upper left panel to the lowest rates in the lower right panel. As for the \geckos\ galaxies \citep{fraser-mckelvie:2025} we see a large spread in sizes for the small mass bin, showing that we indeed capture the global behaviour of what is present in the \geckos\ sample.

\section{Classification by star formation}\label{sec:classifications}

\begin{figure}
  \begin{center}
    \includegraphics[width=1.\columnwidth]{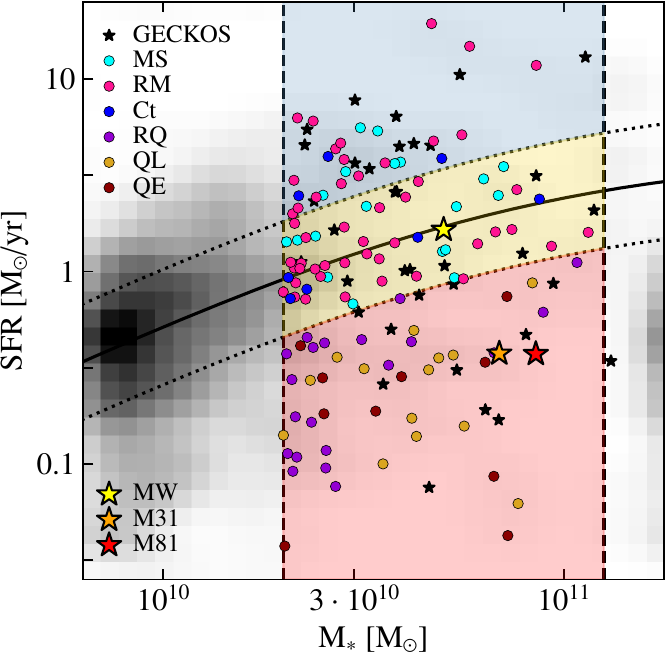}
    \caption{
        Comparison of the \geckos\ (black stars) and \magpath\ (circles) samples with respect to the star formation main sequence.
        The colours of the individual data points (c.f. the background colour) indicate the star formation history classes as introduced by \citet[]{fortune:2025}. Accordingly, active galaxies are shown in cyan (main-sequence-evolved, "MS"), blue (caught, "Ct"), and pink (rejuvenated, "RM"). Passive galaxies are shown in lilac (with rejuvenation cycles, "RQ"), quenched at $z<1$ (dark blue, "QL"), or at $z>1$ (dark red, "QE").
        Star-symbols mark observations, with black stars showing the \geckos\ galaxies (see van de Sande et al. in prep.). Among the observational data are three highlighted galaxies, with the Milky Way \citep[see][]{bland-hawthorn:2016:gerhard} in yellow, M31 in red \citep[see][]{rahmani:2016}, and M81 \citep[see][]{kudritzki:2012,lanz:2013} as poster child galaxies for their given behaviour with respect to the main sequence.
        The black solid and dotted lines are the SFMS adaptation with a $\pm 0.3$ dex scatter used to divide the samples into super-main-sequence (blue region), main-sequence (yellow region) and sub-main-sequence galaxies (red region).
        In addition, the vertical dashed lines highlight the selected stellar mass range of the samples within $10.3 \leq \txt{log}(M_*/\txt{M_\odot}) \leq 11.1 $.
        The grey heat map shows the distribution of the \textsc{Magneticum} field galaxies beyond the sample used in this work.
        The example galaxies visualised in \autoref{fig:mockobs} are marked by black rings with larger line width than other coloured circles.
    }
    {\label{fig:sfms}}
    \end{center}
\end{figure}

First we examine the star formation properties of our simulated galaxy sample in comparison to the \geckos\ galaxies. To this end, Fig.~\ref{fig:sfms} shows the star formation rates of the 120 simulated galaxies (filled circles) and the \geckos\ galaxies (black stars) against stellar mass. The black dashed line marks the lower mass limit selected for this study, and the star formation main sequence as used by the \geckos\ survey.

The simulated galaxies and \geckos\ (van de Sande et al. in prep) cover the range of $10.3\leq \txt{log}(M_*\ [\txt{M}_\odot])  \leq 11.1$ and $-1.6 \leq \txt{log}(\txt{SFR}\ [\txt{M_\odot}\txt{yr}^{-1}]) \leq 1.4$ similarly, clustering around the main sequence fit and fading out towards lower star formation rates and higher masses.
The distribution of simulated galaxies beyond the mass range in this work is outlined by the grayscale heat map, which agrees well in the lower-mass range with the main sequence fit adapted for the \geckos\ sample (black solid line and black dotted lines for a $\pm 0.3$ dex range). At $M_* > 10^{10.3}$ the distribution is less clearly confined to the fit. This general broadening is also noticeable in the underlying observational data.

To predict the differences in evolution scenarios of \geckos\ galaxies on, below, and above the star-forming main sequence (SFMS) at $z\approx0$, we employ two classification schemes on the \magpath\ galaxies.
First, we use the in-situ SFHs of galaxies traced through the simulation to identify long-term quenching and rejuvenation cycles with respect to the SFMS across cosmic time to split the galaxies into six different classes (see previous work by \cite{fortune:2025} for more details). 
In short, the classes correspond to SFH scenarios as follows:
\begin{itemize}
    \item Galaxies that have always \textbf{evolved on the SFMS}. Those galaxies are abbreviated as \properquote{\textbf{MS-evolved}} and marked by cyan colours.
    \item Galaxies that have diverted from the main sequence but maintained a low SFR, until getting \textbf{caught} by the SFMS (short \properquote{\textbf{Ct}}, blue colours). This is possible due to the decline of the SFMS towards lower redshifts \citep[see e.g.,][]{pearson:2018,leslie:2020,popesso:2023}. 
    \item Following the approach by \citet{fortune:2025}, rejuvenated galaxies have recovered sustained star formation after a quiescent period during their SFHs. We further differentiate according to their eventual positions with respect to the SFMS and thus find \textbf{main-sequence rejuvenators} (\properquote{\textbf{RM}}, magenta colours) and \textbf{quenched rejuvenators} (\properquote{\textbf{RQ}}, lilac colours).
    \item Galaxies that have simply quenched after an initial evolution along the SFMS are classified according to their moment of quenching. We consider galaxies that quenched before $z>1$ as \textbf{quenched early} (\properquote{\textbf{QE}}, burgundy colours) and those that quenched after $z<1$ as \textbf{quenched late} (\properquote{\textbf{QL}}, orange colours)
\end{itemize}

As shown in \autoref{tab:classmemberfractions}, for the simulated galaxies we find that those with rejuvenation cycles represent the largest group overall. Rejuvenated galaxies are twice as common as main-sequence evolved galaxies, indicating that for Milky Way-like galaxies rejuvenation cycles are more prevalent than a consistent evolution along the SFMS. Rejuvenation cycles are also the most likely scenario among sub-MS galaxies. This is in excellent agreement with the findings by \citet{munozlopez:2025} from observations at $0.1<z<0.9$, who report multiple star formation events in 85\% of their galaxies.
The high prevalence of rejuvenation among galaxies was already demonstrated by \citet[]{fortune:2025}, but we show in this work that this holds even when selecting galaxies in the Milky Way-range of stellar masses and star formation rates of the \geckos\ sample.

The second classification scheme is directly taken from the approach by the \geckos\ team, and is shown by the three coloured regions in \autoref{fig:sfms}. It splits the sample based purely on the current star formation rates into super-main-sequence (super-MS, steel blue), main-sequence (MS, light yellow), and sub-main-sequence (sub-MS, red) galaxies. As demonstrated by the numbers given in \autoref{tab:classmemberfractions}, the super-MS and MS galaxies are composed of Caught, Main-Sequence, and Rejuvenated-MS galaxies, while the sub-MS class contains only galaxies that have been quenched at some point, all of which are expected given the definitions. Overall, rejuvenated galaxies account for the majority of galaxies in all three classes.

To better highlight the three classes from classification scheme two, we include in \autoref{fig:sfms} three observed galaxies that are not part of the \geckos\ sample but are representative examples for their class: The Milky Way as an MS-class galaxy, M81 and Andromeda, that are sub-MS galaxies. As can be seen, all three of these galaxies are placed well among both the \geckos\ galaxies and the simulated \geckos\ analogues.

\begin{table*}[]
\centering
\def\arraystretch{1.2}
\begin{tabular}{|*{7}{c|}{|c|}}
    \hline
         & MS-evolved       & Rejuvenator MS   & Caught                     & Rejuvenator Quenched & Quenched Late    & Quenched Early             & All              \\ \hline
Super-MS & \gradient{23} \% & \gradient{65} \% & \gradient{12} \% & \cellcolor{lightgray} & \cellcolor{lightgray} & \cellcolor{lightgray} & \gradient{22} \%  \\
MS       & \gradient{26} \% & \gradient{64} \% & \gradient{10} \% & \cellcolor{lightgray} & \cellcolor{lightgray} & \cellcolor{lightgray} & \gradient{42} \%  \\
Sub-MS   & \cellcolor{lightgray} & \cellcolor{lightgray} & \cellcolor{lightgray} & \gradient{45} \% & \gradient{32} \% & \gradient{23} \% & \gradient{37} \%  \\ \hline \hline
All      & \gradient{16} \% & \gradient{41} \% & \gradient{7} \% & \gradient{17} \% & \gradient{12} \% & \gradient{8} \% &  \\ \hline
\end{tabular}\medskip
    \caption{
        Fractions of galaxies with each SFH characterisation (columns, corresponding to the galaxy classes defined by \citet{fortune:2025}). The fractions are shown for galaxies above, on and below the SFMS at $z \approx 0$ (rows). The bottom row and right-most column show the total fractions for each classification scheme.
        The colour intensity visualises the percentage akin to a heat map.
    }
  {\label{tab:classmemberfractions}}
\end{table*}

\section{Mass assembly}\label{sec:assembly}

\begin{figure*}
  \begin{center}
    \includegraphics[width=.99\textwidth]{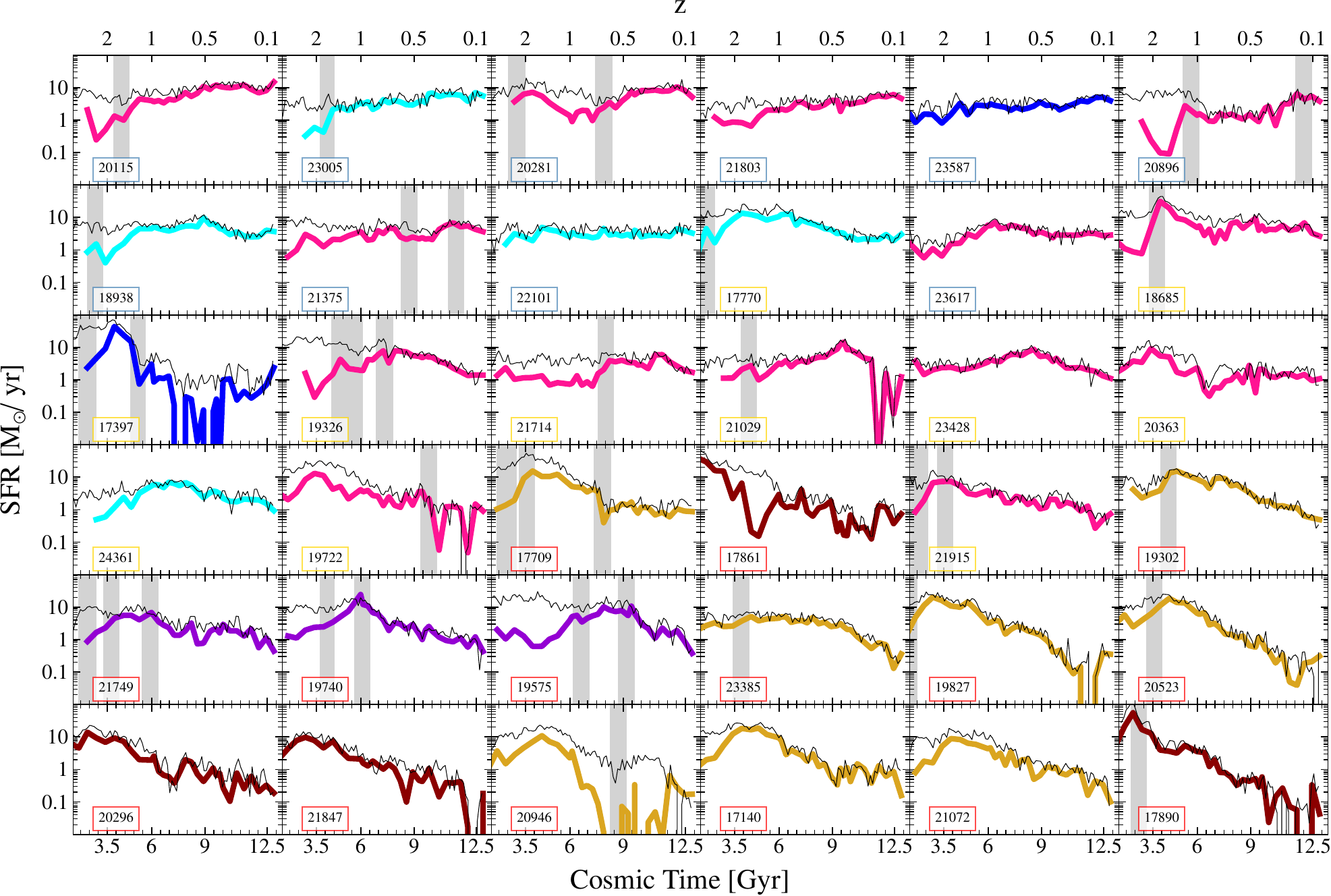}
    \caption{In-situ SFR (coloured lines) and total SFR (black lines) evolution of each example galaxy shown in \autoref{fig:mockobs}.
    In-situ values are calculated using the data of gas particles in each galaxy at each snapshot. The total SFR data are derived from the stellar ages and initial masses of star particles of each galaxy at $z\approx 0$. Therefore, the difference between the two lines indicates accreted ex-situ stars.
    The colours indicate their SFH classes according to the classification adapted from \citet{fortune:2025}.
    Light gray vertical bars highlight 500 Myr time windows leading up to a major merger event.
    }
    {\label{fig:examplesfhs}}
    \end{center}
\end{figure*}

Having selected a comparable sample of \geckos-like galaxies in the simulation, we can now consider their evolution.
In \autoref{fig:examplesfhs} we show the formation histories of the subset of galaxies in \autoref{fig:mockobs}, ordered in the same way by their SFR from high (top left) to low (bottom right), plotting their in-situ (total) SFR as coloured (thin black) lines. 
Most of the higher-SFR galaxies at $z\approx 0$ have SFRs that are overall increasing with redshift, while lower-SFR galaxies at $z\approx 0$ show a higher SFR at cosmic dawn.
Among rejuvenating galaxies (pink and lilac), we find greater differences between in-situ and total star formation, indicating larger contributions from mergers compared to galaxies that remained on the MS until $z=0$ or quenched and did not rejuvenate.
Overall, galaxies with higher final SFR show generally rising SFHs toward $z=0$, while those currently found as sub-MS galaxies show strong early peaks in SFR and then a consistent decline toward $z=0$. 

\begin{figure}
  \begin{center}
    \includegraphics[width=.85\columnwidth]{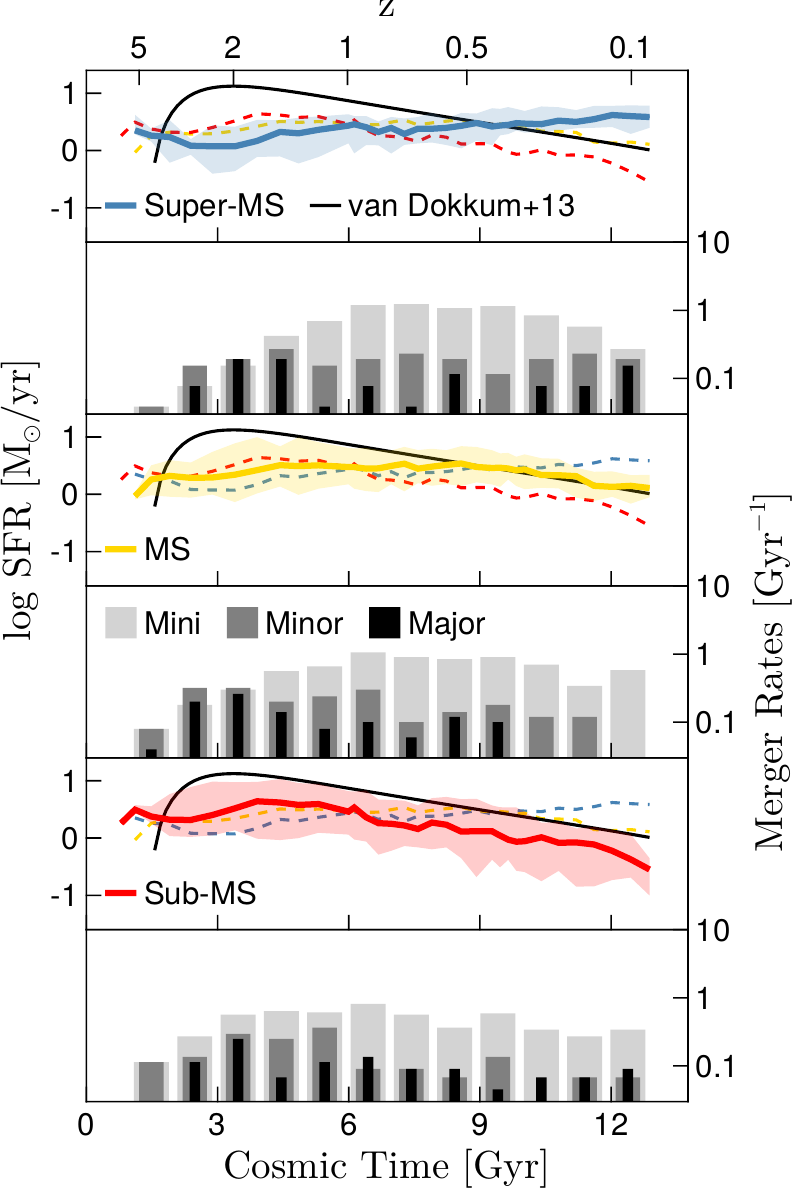}
    \caption{
    Evolution of median in-situ SFRs across cosmic time for each class (solid lines) according to their position relative to the star formation main sequence at $z \approx 0$ (sub-panels with left-hand axis labels).
    The other classes are shown as dotted lines for comparison.
    The shaded regions highlight the 1-$\sigma$ scatter around the median values. The black solid thin line in all panels marks the SFR evolution derived by \citet{vandokkum:2013} from the stellar mass evolution of MW progenitors in observations.
    Every other sub-panel (right-hand axis labels) shows three histograms of average merger rates of each galaxy class within ${\sim}1$~Gyr time bins, with major mergers (stellar mass ratio of $ r_* \geq 1{:}3 $) in black, minor mergers ($ 1{:}3 < r_* \leq 1{:}10$) medium gray and mini mergers ($ 1{:}10 < r_* \leq 1{:}100$) in light gray.
    } 
    {\label{fig:SFR_vs_tc_GECKOSclasses}}
    \end{center}
\end{figure}

To quantify the trends seen for the 36 individual example galaxies, we group the SFHs according to the two classification schemes that we introduced in \autoref{sec:classifications}. To this end, \autoref{fig:SFR_vs_tc_GECKOSclasses} shows the median SFRs across cosmic time according to their current location relative to the SFMS, with the upper panel showing the Super-MS (blue), the third panel showing the MS galaxies (yellow), and the fifth panel showing the sub-MS galaxies (red). We find that super- and main-sequence galaxies show rising or flat SFHs, respectively, while sub-main-sequence galaxies peak early ($z>1$) and have since declined. 
Super-MS galaxies have only recently risen to their final high SFR, with comparable behaviour to the MS galaxies up until $z=0.5$. Post $z=0.5$ MS galaxies show a shallow decline that, by definition, follows the redshift evolution of the SFMS.

This also correlates with a difference in their merger histories, which are shown as gray histograms below the SFR plots (even-numbered panels): Super-MS galaxies undergo both minor (gray) and major (black) mergers since $z=0.5$, with especially major mergers being common around $z=0.1$. As shown in Appendix ~\ref{sec:A_assembly}, we find these mergers to be generally gas-rich, in agreement with the fact that a starburst is currently ongoing. MS galaxies, in contrast, have had fewer minor and no major mergers since $z=0.5$. This indicates that a super-MS state requires an overall later formation and a recent merger, which is expected to lead to quenching post-starburst \citep[e.g. ][]{gomez-guijarro:2022}, while a continuous growth on the main sequence requires nearly no massive merger events at lower redshifts. For the sub-MS galaxies, we find that mergers of all kinds are possible below $z=0.5$, and as shown in Sec.~\ref{sec:A_assembly} these mergers are always gas-poor. Overall, all types of mergers occur for all three classes before $z=1$. The fact that all these galaxies, even those with gas-poor merger events, still show disk-like morphologies is in agreement with what was found by \citet{karademir:2019} from isolated test simulations, namely that even gas-poor minor mergers do not need to destroy galaxy disks if their infall orbit is circular and not radial.

Our findings that galaxies with higher SFRs at $z\approx0$ had lower SFRs at cosmic noon could be thought to naturally arise when selecting galaxies of similar final stellar masses. However, in cases where the galaxy does not evolve along the SFMS, which we demonstrate to be the case for the majority of galaxies, the duration and amount of rejuvenation a galaxy experienced could result in peaked SFRs at high and low redshift simultaneously. We find here that this is typically not the case and that the low-redshift SFR is indeed inversely related to the high-redshift SFR, similar to prior findings by \citet[]{savelli:2025} on the EAGLE and TNG simulations.

\begin{figure}
  \begin{center}
    \includegraphics[width=.8\columnwidth]{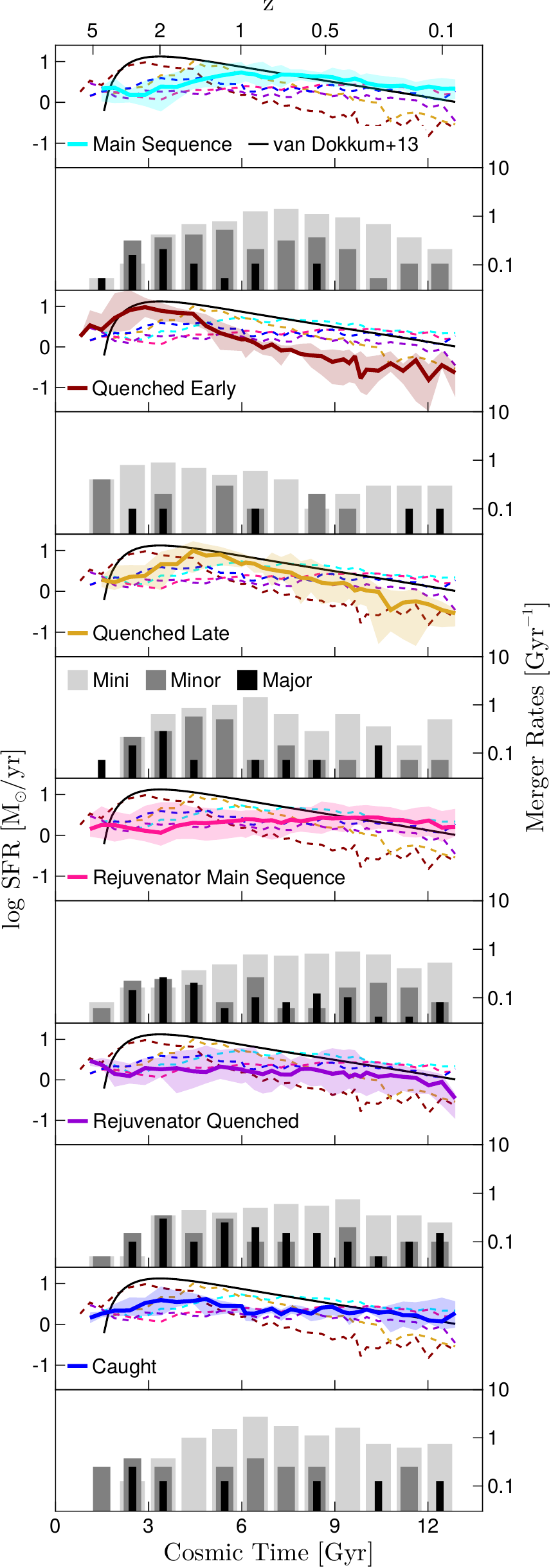}
    \caption{ 
    Similar to Fig.~\ref{fig:SFR_vs_tc_GECKOSclasses} but for the first classification scheme: 
    Evolution of median in-situ SFRs across cosmic time for each SFH class (sub-panels with left-hand axis labels).
    The other classes are shown as dotted lines for comparison.
    The shaded regions highlight the 1-$\sigma$ scatter around the median values. The black solid thin line in all panels marks the SFR evolution derived by \citet{vandokkum:2013} from the stellar mass evolution of MW progenitors in observations.
    Every other sub-panel (right-hand axis labels) shows three histograms of average merger rates of each galaxy class within ${\sim}1$~Gyr time bins with major mergers (Stellar mass ratio of $ r_* \geq 1{:}3 $) in black, minor mergers ($ 1{:}3 < r_* \leq 1{:}10$) in medium gray and mini mergers ($ 1{:}10 < r_* \leq 1{:}100$) in light gray.
    }
    {\label{fig:SFR_vs_tc_SFHclasses}}
    \end{center}
\end{figure}

Next, we again show the SFH and merger histograms of our sample of galaxies in \autoref{fig:SFR_vs_tc_SFHclasses}, but now split them according to the classification scheme from \citet{fortune:2025} based on their SFHs. 
As MS-evolving galaxies (cyan), rejuvenating MS galaxies (pink), and caught-type galaxies (blue) are also the MS and super-MS galaxies at $z\approx 0$, their SFHs show similar behaviour to that found in \autoref{fig:SFR_vs_tc_GECKOSclasses} for MS and super-MS galaxies, with flat or rising SFR toward $z=0$. 
Galaxies of the quenched early (dark red), quenched late (dark yellow), and rejuvenator quenched (lilac) classes fall into the sub-MS category, and thus also show the highest early SFRs, subsequently decreasing toward $z\approx 0$ (starkly for quenched early, while more gradually for the other two classes). As expected, both types of rejuvenating galaxies show a large scatter in their SFRs throughout cosmic time.  As before, the histograms indicate the rate per galaxy per gigayear of mini (light gray), minor (medium gray) and major mergers (black). We find that MS-evolved galaxies lack major mergers after $z\approx 1$, but together with rejuvenated main-sequence galaxies show the highest rate of late-time mini and minor mergers. These lower-mass mergers tend to be more gas-rich, as we show and discuss further with \autoref{fig:SFH_mergers} in the appendix.

Rejuvenators overall (including those that end up as quenched) show the highest major merger accretion rates, supporting this scenario as a key process to destabilise a galaxy's state, leading to quenching. 
The right-most light gray bins in \autoref{fig:SFH_mergers} indicate that ending up on the SFMS at $z=0$ depends on a high gas-rich mini-merger accretion at low redshifts.
Furthermore, late quenched galaxies show a noticeably higher rate of mergers as compared to those that quenched early, indicating that the early quenched galaxies might not have quenched through mergers but rather strong stellar feedback as a consequence of starbursts fuelled by efficient isotropic gas accretion, a processes common only at high redshift \citep{kimmig:2025a}. 
\citet{kimmig:2025a} also showed that this formation enhances SMBH growth, increasing AGN feedback and inhibiting possible rejuvenation.
Finally, caught-type galaxies appear to show high major merger rates possible at all redshifts, but as they are the smallest sub-sample, conclusions about their formation are to be drawn with care. 

\begin{figure}
  \begin{center}
    \includegraphics[width=.9\columnwidth]{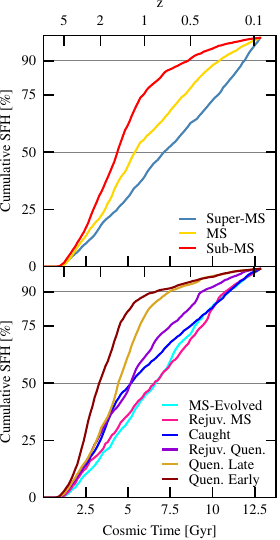}
    \caption{
    Median cumulative SFHs derived from the stellar ages of each galaxy at $z\approx 0$. 
    The upper panel shows the evolution for galaxies which end up above (blue), on (yellow) and below (red) the main sequence.
    The lower panel shows the evolution for galaxies classified according to quenching and rejuvenation cycles in their in-situ SFHs.
    }
    {\label{fig:class_agehist}}
    \end{center}
\end{figure}

The collective formation pathways shown in  \autoref{fig:SFR_vs_tc_GECKOSclasses} and \autoref{fig:SFR_vs_tc_SFHclasses} can be summarised as the median cumulative SFHs shown in \autoref{fig:class_agehist}, normalised by their final mass. We note that we include here all stars (in-situ and ex-situ), to demonstrate when the stars of each galaxy class were formed. We list the median formation of $50\%$ and $90\%$ of the stellar masses explicitly in \autoref{tab:assemblytime} in the appendix.

As expected, we find super-MS galaxies to peak late, while sub-MS galaxies have finished forming more than three-quarters of their stars by $z\approx1$ (upper panel of \autoref{fig:class_agehist}). These curves are reminiscent of the trend with stellar mass found by \citet{mcdermid:2015}, where the super-MS galaxies closely follow the shape of their low-mass sample ($9.5\leq\log{(M_{*} [\txt{M_\odot}])}<10$), while our sub-MS galaxies are comparable to their galaxies with $10.5\leq\log{(M_{*} [\txt{M_\odot}])}<11$. The same systematic difference in SFHs can be found when splitting between higher- and lower-mass galaxies as well as when comparing sub- and super-MS galaxies from the same mass range. We thus expect a galaxy's SFH to tend toward earlier and more bursty formation as its stellar mass increases and current-day SFR decreases. 

When we instead split the sample by their SFH class (lower panel of \autoref{fig:class_agehist}), we see that including ex-situ formed stars does not result in curves significantly deviating from our expectations. Early and late quenched galaxies finish forming $90\%$~of their stars first, followed by quenched rejuvenators, with later mergers bringing in negligible amounts of young stars for all three classes. Caught, rejuvenated main sequence and MS-evolved galaxies reach $90\%$~of their final stellar mass at similar times, where the caught galaxies show the earliest rise and thus consistently lowest SFR at later times, without fully quenching. We find the rejuvenated main sequence galaxies to have formed half their stellar mass around a gigayear earlier than MS-evolved galaxies, indicating that a particularly massive older component is a potential indication of SFR rejuvenation in present-day main sequence galaxies. 

We find that MS-evolved galaxies all experienced their last major merger at $z\geq1$, or $\sim 8$ Gyr ago. This matches expectations for the Milky Way, with the last major merger, Gaia-Sausage-Enceladus, expected to have occurred 8 to 11 Gyr ago \citep[][]{belokurov:2018, helmi:2018}. While rare, these types of galaxies also best represent the expected evolution history of the Milky Way, with constant ongoing star formation across cosmic time, lying on or mostly below the SFMS. 

\section{Impact on the size--mass relation}\label{sec:masssizerelation}

\begin{figure*}
	\centering
    \includegraphics[width=.99\textwidth]{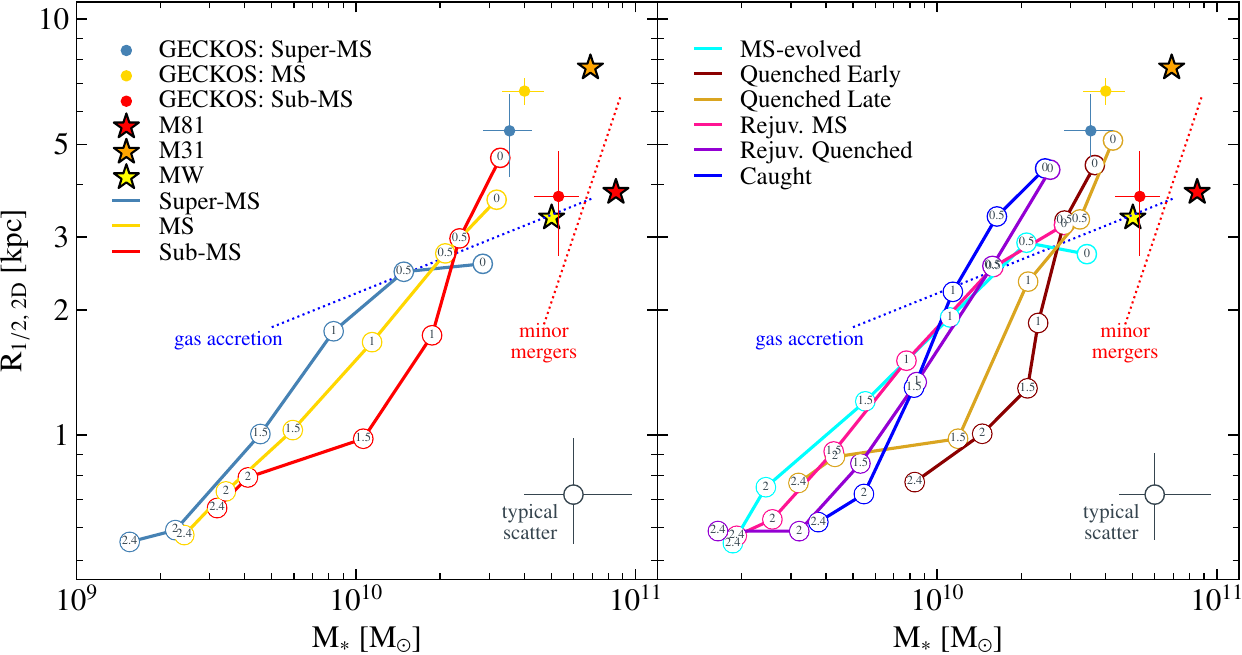}
	\caption{
        Median size--mass evolution of each galaxy class with randomly projected half-mass radii, by adapting the projection onto the xy plane of the simulation.
        We highlight the evolution by connecting the median values at different redshifts given by the number in each circle.
        The \geckos\ data (van de Sande et al. in prep) is represented by three data points for median values of super-, sub-, and main-sequence galaxies.
        The typical 50th-percentile scatter is indicated at the bottom right of each panel.
        The \geckos\ data and the values for the Milky Way, M31, and M81 \citep{hammer:2007, yin:2009, courteau:2011, gong:2023} have been shifted to account for methodological differences to the simulation data. The unmodified values are shown in \autoref{fig:masssize_projections} in the appendix.
        Dotted lines show the power-law fit to the size--mass evolution from SDSS observations for Milky Way-mass progenitors (blue) and more massive galaxies (red, shifted to lower masses for visibility) as derived by \citet[]{vandokkum:2013}.
        We show the explicit distribution of each sample on the size--mass relation at $z\approx 0$ in \autoref{fig:sampleMassSize} in the appendix.
        \textit{Left:} Three sub-samples according their $\Delta\txt{MS}$ values at $z\approx 0$.
        \textit{Right:} Six sub-samples according to their in-situ SFHs.
	}
    \label{fig:masssize_evo}
\end{figure*}

The characteristic size of a galaxy is shaped by the channel of mass assembly.
A high gas accretion rate and gas-rich mergers lead to more compact galaxies as compared to gas-poor mergers, because gas can efficiently lose angular momentum through torque from pressure gradients, while stars cannot.
At the same time, settling into a disk or spiral arms also increases the size of a galaxy.
To investigate trends with galaxy size, in \autoref{fig:masssize_evo} we show the size--mass evolutionary tracks of each galaxy class split by their $\Delta\txt{MS}(z=0)$ (left panel) or their SFHs (right panel), and compare them to those derived by \citet[]{vandokkum:2013} based on data from the SDSS as well as the 3D-HST and CANDELS surveys.
They reconstructed the assembly history of Milky Way-mass galaxies (blue dotted line) and more massive galaxies (red dotted line). For the Milky Way-mass galaxies, they assumed growth driven by gas accretion, which effectively leads to a shallower growth in size compared to the growth in mass, in good agreement with the finding that the size of disk galaxies only evolves very little with mass and redshift \citep[e.g.,][]{vanderwel:2014}. On the other hand, for the more massive galaxies, a multiple-minor-merger scenario is assumed, which is known to cause a stronger growth in size compared to the mass growth, by a factor of 4 compared to a factor of 2 that is expected for gas-poor major mergers \citep{naab:2009}.
All lines shown in this figure show the evolution from $z\approx 2.4$. We show the typical scatter on each data point in the bottom-right of each panel. For the individual error bars for each curve, see Fig.~\ref{fig:masssize_classes}. 

For \autoref{fig:masssize_evo} (left panel), we find that at later times ($z \lesssim 0.5 $) super-MS (blue) and MS galaxies (yellow) closely follow the evolution expected from gas accretion-driven growth of Milky Way galaxy progenitors (blue dashed), while sub-MS galaxies (red) almost exactly match the slope of more massive galaxies \citep[red dotted line, see][]{vandokkum:2013}, which is the same slope as found by \citet{naab:2009} for galaxies accreting lower mass gas-poor mergers. As such, finding the same slope in the late-time evolution of our sub-MS galaxies is indicative of mass assembly dominated by lower-mass gas-poor merger scenarios as found already in Fig.~\ref{fig:SFR_vs_tc_GECKOSclasses}. It is interesting to note that the super-MS galaxies have become more compact from $z=0.5$ to $z=0$ when considering the half-light radii shown in \autoref{fig:masssize_projections}, while the mass-weighting leads to a shallower growth. This suggests that the induced starburst forms the majority of new stars in the centre of the galaxy at $R<R_{1/2}$, thereby shrinking the effective size of the galaxy. This is consistent with the results from \citet{teklu:2023} who found that the star formation efficiency peaks at the centres of galaxies despite star formation scattering to larger radii towards $z=0$ due to cold gas moving outwards. 
In addition, \citet{fortune:2025} have previously shown that the mean stellar age most consistently declines towards galactic centres for MS-evolved galaxies, which also display a more consistent compaction here (cyan-coloured line in \autoref{fig:masssize_evo}).

When classifying galaxies according to the SFHs, we find similar systematic differences between size--mass growth tracks compared to the classification according to the galaxies' final SFRs. First, we note that the early quenched galaxies (dark red) follow the growth-by-minor-merger track exclusively from $z \approx 2$, as expected. The late-quenched galaxies (dark yellow) first grow by gas accretion up to $z=1.5$ with a slope comparable to the MW-like galaxies as found by \citet{vandokkum:2013}, and instead are comparable to the track that the super-MS galaxies show at late times. This is indicative of a starburst, after which they then grow via minor mergers. On the opposite end, the MS-evolved (cyan) and main sequence rejuvenated galaxies (pink) grow consistently with a track between that of pure gas accretion and minor mergers. While the two classes evolve similarly on average, as was the case for their median SFRs in \autoref{fig:SFR_vs_tc_SFHclasses}, the impact of rejuvenation can be seen in the median stellar masses at each redshift. They are initially similar, then the MS-evolved galaxies grow more massive as the rejuvenators go through one or more phases of quiescence, before they catch up to the MS-evolved galaxies by $z=0.5$ again. 
The MS-evolved galaxies (cyan) show a slight decline in size within $0.5>z>0$ while the rejuvenators do not, even though they both grow by similar amounts in stellar mass over this time period. 
While this difference is small compared to the scatter, it is consistent with the radial trends of mean stellar ages shown by \citet{fortune:2025}.

The caught-type galaxies (blue) are the only SFH class that is on or above the SFMS and reach high enough half-mass and half-light radii (see Appendix ~\ref{sec:A_masssize}) to compare to the \geckos\ survey results. This class also starts at higher masses than MS-evolved galaxies and could be better compared to the expectations from observations for Milky Way progenitors. However, by following their blue track in \autoref{fig:masssize_evo} we can see that they show the most pronounced two-phase inside-out growth scenario by developing massive compact cores until $z\approx 2$ and then overtaking the rejuvenating and MS-evolving galaxies in size. 
In this second phase they grow in size with a slope as steep as quenched galaxies (dark red and dark yellow) while still maintaining a constant SFR and returning to the SFMS at $z=0$.

The differences in slopes of the size--mass evolution tracks do not change if we use half-light instead of half-mass radii, or under different projections, as shown in the Appendix in Fig.~\ref{fig:masssize_projections}. The only prominent difference is that the luminosity-weighting enhances the drop in size for the super main sequence galaxies after $z=0.5$. This is in agreement with aforementioned findings of star formation mainly taking place in the centres of galaxies. Additionally, this enhanced luminosity-weighted compaction of super-MS galaxies highlights that especially starbursts concentrate in the galactic centres.

Lastly, we tested whether the different formation pathways leave observable imprints beyond the star formation properties and the half-mass radii. We tested the average stellar ages, the average stellar metallicities, the size, the angular momentum, and the in-situ fraction even if the latter is not observable, with the results shown in Fig.~\ref{fig:scaling_relations}. We find a weak correlation of the age with the star formation histories, with less star-forming galaxies overall being older, but galaxies with rejuvenation cycles can not be identified based on galaxy masses and mean stellar ages. MS-evolving galaxies follow the overall lowest ages per mass, but the scatter for all other classes is too large for a clear distinction (see seventh and eighth columns of Fig.~\ref{fig:scaling_relations}. \citet{fortune:2025} have shown that using stellar ages and metallicities allows for a distinction. We find no other correlation with any of the parameters and the star formation history. We also see that the in-situ fractions are correlated with the metallicities, with higher metallicity galaxies having larger in-situ fractions, and the size, in that larger galaxies are more metal-poor and have lower in-situ fractions, which agrees with results by \citet{davison:2020} based on EAGLE simulations. 
For more details regarding this correlation between metallicity and in-situ fractions, we refer to the work by Remus et al., to be submitted.

\section{Conclusion}\label{sec:conclusion}

We used the \magpath\ cosmological hydrodynamical simulations to trace the evolution of Milky Way-mass galaxies.
To compare to galaxies in the \geckos\ survey, we adopt a mass limit of $10^{10.3}\txt{M_\odot} \leq M_* \leq 10^{11}\txt{M_\odot}$, and star-formation rate of $10^{-1.6}\txt{M_\odot}\txt{yr}^{-1} \leq \txt{SFR} \leq 10^{1.4}\txt{M_\odot}\txt{yr}^{-1}$.
We adopted two ways to split the galaxy sample into groups: 1) by their location in the $M_*$ versus SFR plane at $z=0$ relative to the star-forming main sequence (SFMS), and 2) by their in-situ star formation histories through cosmic time, with classes as defined by \citet{fortune:2025}. \\

\noindent
Our main conclusions are as follows:

\noindent
\textbf{i)} \textit{Two thirds of the galaxies have undergone cycles of evolution along and below the SFMS}. Among galaxies on or above the star formation main sequence at $z\approx 0$, around two thirds of galaxies fall into that category rather than evolving along the main sequence. Among more passive galaxies today, rejuvenation cycles still affected almost half of the sample. This agrees with recent observational results reporting 85\% of MUSE-observed galaxies in the CANDELS/GOOD-S and CANDELS/COSMOS fields at $0.1<z<0.9$ show more than one episode of star formation \citep{munozlopez:2025}.

\noindent
\textbf{ii)} \textit{On average, a galaxy's SFR at low redshift is inversely related to their high-redshift SFRs}. Neither galaxies that have evolved along the SFMS nor galaxies with rejuvenation cycles reach the high SFRs expected from observations for the Milky Way at high redshifts \citep{haywood:2016,helmi:2018,xiang:2025}, suggesting that the Milky Way formed a large fraction of its mass before $z<2$. 

\noindent
\textbf{iii)} \textit{The best overall Milky Way comparable average SFH emerges for caught-type galaxies}, which show fast mass growth until $z \approx 2$ and also remain star-forming until $z\approx 0$. However, we find this type of SFH only for $5\%$ of galaxies in our sample and $ \sim 9\% $ among MS and super-MS galaxies (see \autoref{tab:classmemberfractions}).
\textbf{iv)} \textit{A position above the SFMS (i.e. a starburst galaxy) at $z=0$ is achieved through gas-rich major merger interaction in the past $\approx2$ Gyr}. In contrast, MS galaxies do not accrete major mergers below $z\approx 0.5$ and also experience significantly less minor mergers towards $z \approx 0$. We find that super main sequence galaxies have starbursts in the inner parts of the galaxy, effectively compacting the galaxy, in agreement with observations \citep[e.g.,][]{gomez-guijarro:2022}.
    
\noindent
\textbf{v)} \textit{Our sample of galaxies reproduces expected size growth rates as a function of stellar mass for the two modes of minor-merger-driven growth as predicted by \citet{naab:2009} and gas-accretion-driven as found by  \citet{vandokkum:2013} for MW-analogues, while the rate for gas accretion only appears after $z<1$.} Sub-main sequence galaxies nearly match the slope predicted for multiple gas-poor minor-merger growth, while main sequence galaxies more closely resemble the gas accretion slope. Super main sequence galaxies show a decline in half-light radii below $z=0.5$, where they are also dominated by gas-rich (major) mergers, indicative of star formation more towards the central areas than for undisturbed disk galaxies. In addition, more passive galaxies grow along with the merger-driven rate while displaying lower merger rates, indicating that the key factor is the deprivation of in-situ star formation. At high redshift, the simulated galaxies are more compact compared to observations and also tend to be less massive at cosmic noon.

\noindent
\textbf{vi)} We find our results to be independent of chosen projections or weighting by luminosity compared to mass, as the relative differences between classes and their size--mass evolution slopes persist. Noticeable differences appear for starburst galaxies, which show a clear compaction signal with luminosity-weighted radii, and when choosing a face-on view, which leads to overall larger radii.

\noindent
\textbf{vii)} The average stellar age or current SFR on their own are a weak tracer for the formation history of a galaxy. It allows for estimates regarding when the bulk of stars were generally formed, but not the occurrence of rejuvenation cycles. We do not find any correlation with the metallicity, the in-situ fraction, the size, or the angular momentum in the $j_\ast$-$M_\ast$ plane.

Given the Milky Way's stellar mass at higher redshifts ($z\gtrsim2$), it can not have evolved along the SFMS. Distinctive rejuvenation episodes lead to more concentrated galaxies than the star-forming galaxies in the \geckos\ sample.
This would explain the relatively small Milky Way radius by \citet{hammer:2007} shown in \autoref{fig:masssize_evo}. However, recent work by \citet{lian:2024} support a larger value of $\sim 5.75$~kpc with smaller sizes at higher redshifts. This would match the SFHs of caught-type galaxies that maintain a lower but constant SFR after an initial rapid and compact growth.
Based on our results, we establish expectations for the formation histories of present-day Milky Way-like galaxies as a function of their position relative to the SFMS and their sizes.
By comparing MW-like galaxies, we can reduce the influence of stellar mass and focus on the relationship between different mass assembly modes and galaxy properties.

\begin{acknowledgements}
This work was performed at the LMU Munich with the support by the Excellence Cluster ORIGINS.
The \magpath simulations were performed at the Leibniz-Rechenzentrum with CPU time assigned to the Project {\it pr83li}. GECKOS is based on observations made with ESO Telescopes at the La Silla Paranal Observatory under programme ID 110.24AS. We wish to thank the ESO staff for their support in implementing and carrying out the GECKOS observations. This paper makes use of services that have been provided by AAO Data Central (datacentral.org.au). This work was supported by the Deutsche Forschungsgemeinschaft (DFG, German Research Foundation) under Germany's Excellence Strategy - EXC 2094 – 390783311. We are especially grateful for the support by M. Petkova through the Computational Center for Particle and Astrophysics (C2PAP). LCK acknowledges support by the DFG project nr. 516355818.
SAF, LCK, RSR, and LMV acknowledge support from the German exchange program DAAD-PPP under the Project Number 57750566.
FP acknowledges support from the Horizon Europe research and innovation programme under the Maria Skłodowska-Curie grant “TraNSLate” No 101108180.

\end{acknowledgements}

\bibliography{biblio}

\begin{thebibliography}{89}
\expandafter\ifx\csname natexlab\endcsname\relax\def\natexlab#1{#1}\fi

\bibitem[{{Abramson} {et~al.}(2011){Abramson}, {Kenney}, {Crowl}, {Chung}, {van Gorkom}, {Vollmer}, \& {Schiminovich}}]{abramson:2011}
{Abramson}, A., {Kenney}, J. D.~P., {Crowl}, H.~H., {et~al.} 2011, \aj, 141, 164

\bibitem[{{Antoja} {et~al.}(2018){Antoja}, {Helmi}, {Romero-G{\'o}mez}, {Katz}, {Babusiaux}, {Drimmel}, {Evans}, {Figueras}, {Poggio}, {Reyl{\'e}}, {Robin}, {Seabroke}, \& {Soubiran}}]{antoja:2018}
{Antoja}, T., {Helmi}, A., {Romero-G{\'o}mez}, M., {et~al.} 2018, \nat, 561, 360

\bibitem[{{Antoja} {et~al.}(2023){Antoja}, {Ramos}, {Garc{\'\i}a-Conde}, {Bernet}, {Laporte}, \& {Katz}}]{antoja:2023}
{Antoja}, T., {Ramos}, P., {Garc{\'\i}a-Conde}, B., {et~al.} 2023, \aap, 673, A115

\bibitem[{{Beck} {et~al.}(2016){Beck}, {Murante}, {Arth}, {Remus}, {Teklu}, {Donnert}, {Planelles}, {Beck}, {F{\"o}rster}, {Imgrund}, {Dolag}, \& {Borgani}}]{beck:2016}
{Beck}, A.~M., {Murante}, G., {Arth}, A., {et~al.} 2016, \mnras, 455, 2110

\bibitem[{{Belokurov} {et~al.}(2018){Belokurov}, {Erkal}, {Evans}, {Koposov}, \& {Deason}}]{belokurov:2018}
{Belokurov}, V., {Erkal}, D., {Evans}, N.~W., {Koposov}, S.~E., \& {Deason}, A.~J. 2018, \mnras, 478, 611

\bibitem[{{Bland-Hawthorn} \& {Gerhard}(2016)}]{bland-hawthorn:2016:gerhard}
{Bland-Hawthorn}, J. \& {Gerhard}, O. 2016, \araa, 54, 529

\bibitem[{{Bland-Hawthorn} {et~al.}(2019){Bland-Hawthorn}, {Sharma}, {Tepper-Garcia}, {Binney}, {Freeman}, {Hayden}, {Kos}, {De Silva}, {Ellis}, {Lewis}, {Asplund}, {Buder}, {Casey}, {D'Orazi}, {Duong}, {Khanna}, {Lin}, {Lind}, {Martell}, {Ness}, {Simpson}, {Zucker}, {Zwitter}, {Kafle}, {Quillen}, {Ting}, \& {Wyse}}]{bland-hawthorne:2019}
{Bland-Hawthorn}, J., {Sharma}, S., {Tepper-Garcia}, T., {et~al.} 2019, \mnras, 486, 1167

\bibitem[{{Bouch{\'e}} {et~al.}(2010){Bouch{\'e}}, {Dekel}, {Genzel}, {Genel}, {Cresci}, {F{\"o}rster Schreiber}, {Shapiro}, {Davies}, \& {Tacconi}}]{bouche:2010}
{Bouch{\'e}}, N., {Dekel}, A., {Genzel}, R., {et~al.} 2010, \apj, 718, 1001

\bibitem[{{Burkert}(2017)}]{burkert:2017}
{Burkert}, A. 2017, \memsai, 88, 533

\bibitem[{{Camps} \& {Baes}(2020)}]{camps:2020:baes}
{Camps}, P. \& {Baes}, M. 2020, Astronomy and Computing, 31, 100381

\bibitem[{{Chevance} {et~al.}(2023){Chevance}, {Krumholz}, {McLeod}, {Ostriker}, {Rosolowsky}, \& {Sternberg}}]{chevance:2023}
{Chevance}, M., {Krumholz}, M.~R., {McLeod}, A.~F., {et~al.} 2023, in Astronomical Society of the Pacific Conference Series, Vol. 534, Protostars and Planets VII, ed. S.~{Inutsuka}, Y.~{Aikawa}, T.~{Muto}, K.~{Tomida}, \& M.~{Tamura}, 1

\bibitem[{{Costantin} {et~al.}(2023){Costantin}, {P{\'e}rez-Gonz{\'a}lez}, {Guo}, {Buttitta}, {Jogee}, {Bagley}, {Barro}, {Kartaltepe}, {Koekemoer}, {Cabello}, {Corsini}, {M{\'e}ndez-Abreu}, {de la Vega}, {Iyer}, {Bisigello}, {Cheng}, {Morelli}, {Arrabal Haro}, {Buitrago}, {Cooper}, {Dekel}, {Dickinson}, {Finkelstein}, {Giavalisco}, {Holwerda}, {Huertas-Company}, {Lucas}, {Papovich}, {Pirzkal}, {Seill{\'e}}, {Vega-Ferrero}, {Wuyts}, \& {Yung}}]{costantin:2023}
{Costantin}, L., {P{\'e}rez-Gonz{\'a}lez}, P.~G., {Guo}, Y., {et~al.} 2023, \nat, 623, 499

\bibitem[{{Courteau} {et~al.}(2011){Courteau}, {Widrow}, {McDonald}, {Guhathakurta}, {Gilbert}, {Zhu}, {Beaton}, \& {Majewski}}]{courteau:2011}
{Courteau}, S., {Widrow}, L.~M., {McDonald}, M., {et~al.} 2011, \apj, 739, 20

\bibitem[{{Croom} {et~al.}(2005){Croom}, {Boyle}, {Shanks}, {Smith}, {Miller}, {Outram}, {Loaring}, {Hoyle}, \& {da {\^A}ngela}}]{croom:2005}
{Croom}, S.~M., {Boyle}, B.~J., {Shanks}, T., {et~al.} 2005, \mnras, 356, 415

\bibitem[{{Davison} {et~al.}(2020){Davison}, {Norris}, {Pfeffer}, {Davies}, \& {Crain}}]{davison:2020}
{Davison}, T.~A., {Norris}, M.~A., {Pfeffer}, J.~L., {Davies}, J.~J., \& {Crain}, R.~A. 2020, \mnras, 497, 81

\bibitem[{{Dekel} \& {Birnboim}(2006)}]{dekel:2006}
{Dekel}, A. \& {Birnboim}, Y. 2006, \mnras, 368, 2

\bibitem[{{Dolag} {et~al.}(2009){Dolag}, {Borgani}, {Murante}, \& {Springel}}]{dolag:2009}
{Dolag}, K., {Borgani}, S., {Murante}, G., \& {Springel}, V. 2009, \mnras, 399, 497

\bibitem[{{Dolag} {et~al.}(2025){Dolag}, {Remus}, {Valenzuela}, {Kimmig}, {Seidel}, {Fortune}, {Stoiber}, {Ivleva}, {Hoffmann}, {Biffi}, {Marini}, {Popesso}, \& {Vladutescu-Zopp}}]{dolag:2025}
{Dolag}, K., {Remus}, R.-S., {Valenzuela}, L.~M., {et~al.} 2025, arXiv e-prints, arXiv:2504.01061

\bibitem[{{Dolag} {et~al.}(2005){Dolag}, {Vazza}, {Brunetti}, \& {Tormen}}]{dolag:2005}
{Dolag}, K., {Vazza}, F., {Brunetti}, G., \& {Tormen}, G. 2005, \mnras, 364, 753

\bibitem[{{Donnert} {et~al.}(2013){Donnert}, {Dolag}, {Brunetti}, \& {Cassano}}]{donnert:2013}
{Donnert}, J., {Dolag}, K., {Brunetti}, G., \& {Cassano}, R. 2013, \mnras, 429, 3564

\bibitem[{{Fall}(1983)}]{fall:1983}
{Fall}, S.~M. 1983, in IAU Symposium, Vol. 100, Internal Kinematics and Dynamics of Galaxies, ed. E.~{Athanassoula}, 391--398

\bibitem[{{Fall} \& {Romanowsky}(2013)}]{fall:2013}
{Fall}, S.~M. \& {Romanowsky}, A.~J. 2013, \apjl, 769, L26

\bibitem[{{Forbes} \& {Remus}(2018)}]{forbes:2018}
{Forbes}, D.~A. \& {Remus}, R.-S. 2018, \mnras, 479, 4760

\bibitem[{{Fortuné} {et~al.}(2025){Fortuné}, {Remus}, {Kimmig}, {Burkert}, \& {Dolag}}]{fortune:2025}
{Fortuné}, S., {Remus}, R.-S., {Kimmig}, L.~C., {Burkert}, A., \& {Dolag}, K. 2025, arXiv e-prints, arXiv:2503.20858

\bibitem[{{Fraser-McKelvie} {et~al.}(2025){Fraser-McKelvie}, {van de Sande}, {Gadotti}, {Emsellem}, {Brown}, {Fisher}, {Martig}, {Bureau}, {Gerhard}, {Battisti}, {Bland-Hawthorn}, {Boecker}, {Catinella}, {Combes}, {Cortese}, {Croom}, {Davis}, {Falc{\'o}n-Barroso}, {Fragkoudi}, {Freeman}, {Hayden}, {McDermid}, {Mazzilli Ciraulo}, {Mendel}, {Pinna}, {Poci}, {Rutherford}, {de S{\'a}-Freitas}, {Silva-Lima}, {Valenzuela}, {van de Ven}, {Wang}, \& {Watts}}]{fraser-mckelvie:2025}
{Fraser-McKelvie}, A., {van de Sande}, J., {Gadotti}, D.~A., {et~al.} 2025, \aap, 700, A237

\bibitem[{{Gallazzi} {et~al.}(2005){Gallazzi}, {Charlot}, {Brinchmann}, {White}, \& {Tremonti}}]{gallazzi:2005}
{Gallazzi}, A., {Charlot}, S., {Brinchmann}, J., {White}, S. D.~M., \& {Tremonti}, C.~A. 2005, Monthly Notices of the Royal Astronomical Society, 362, 41

\bibitem[{{Gillessen} {et~al.}(2012){Gillessen}, {Genzel}, {Fritz}, {Quataert}, {Alig}, {Burkert}, {Cuadra}, {Eisenhauer}, {Pfuhl}, {Dodds-Eden}, {Gammie}, \& {Ott}}]{gillesen:2012}
{Gillessen}, S., {Genzel}, R., {Fritz}, T.~K., {et~al.} 2012, \nat, 481, 51

\bibitem[{{G{\'o}mez-Guijarro} {et~al.}(2022){G{\'o}mez-Guijarro}, {Elbaz}, {Xiao}, {Kokorev}, {Magdis}, {Magnelli}, {Daddi}, {Valentino}, {Sargent}, {Dickinson}, {B{\'e}thermin}, {Franco}, {Pope}, {Kalita}, {Ciesla}, {Demarco}, {Inami}, {Rujopakarn}, {Shu}, {Wang}, {Zhou}, {Alexander}, {Bournaud}, {Chary}, {Ferguson}, {Finkelstein}, {Giavalisco}, {Iono}, {Juneau}, {Kartaltepe}, {Lagache}, {Le Floc'h}, {Leiton}, {Leroy}, {Lin}, {Motohara}, {Mullaney}, {Okumura}, {Pannella}, {Papovich}, \& {Treister}}]{gomez-guijarro:2022}
{G{\'o}mez-Guijarro}, C., {Elbaz}, D., {Xiao}, M., {et~al.} 2022, \aap, 659, A196

\bibitem[{{Gong} \& {Mao}(2023)}]{gong:2023}
{Gong}, J.-Y. \& {Mao}, Y.-W. 2023, \caa, 47, 784

\bibitem[{{Guedes} {et~al.}(2011){Guedes}, {Callegari}, {Madau}, \& {Mayer}}]{guedes:2011}
{Guedes}, J., {Callegari}, S., {Madau}, P., \& {Mayer}, L. 2011, \apj, 742, 76

\bibitem[{{Gunn} \& {Gott}(1972)}]{gunn:1972}
{Gunn}, J.~E. \& {Gott}, III, J.~R. 1972, \apj, 176, 1

\bibitem[{{Hammer} {et~al.}(2007){Hammer}, {Puech}, {Chemin}, {Flores}, \& {Lehnert}}]{hammer:2007}
{Hammer}, F., {Puech}, M., {Chemin}, L., {Flores}, H., \& {Lehnert}, M.~D. 2007, \apj, 662, 322

\bibitem[{{Hayden} {et~al.}(2014){Hayden}, {Holtzman}, {Bovy}, {Majewski}, {Johnson}, {Allende Prieto}, {Beers}, {Cunha}, {Frinchaboy}, {Garc{\'\i}a P{\'e}rez}, \& et~al.}]{hayden:2014}
{Hayden}, M.~R., {Holtzman}, J.~A., {Bovy}, J., {et~al.} 2014, \aj, 147, 116

\bibitem[{{Haywood} {et~al.}(2016){Haywood}, {Lehnert}, {Di Matteo}, {Snaith}, {Schultheis}, {Katz}, \& {G{\'o}mez}}]{haywood:2016}
{Haywood}, M., {Lehnert}, M.~D., {Di Matteo}, P., {et~al.} 2016, \aap, 589, A66

\bibitem[{{Helmi} {et~al.}(2018){Helmi}, {Babusiaux}, {Koppelman}, {Massari}, {Veljanoski}, \& {Brown}}]{helmi:2018}
{Helmi}, A., {Babusiaux}, C., {Koppelman}, H.~H., {et~al.} 2018, \nat, 563, 85

\bibitem[{{Hunt} {et~al.}(2019){Hunt}, {Bub}, {Bovy}, {Mackereth}, {Trick}, \& {Kawata}}]{hunt:2019}
{Hunt}, J. A.~S., {Bub}, M.~W., {Bovy}, J., {et~al.} 2019, \mnras, 490, 1026

\bibitem[{{Karademir} {et~al.}(2019){Karademir}, {Remus}, {Burkert}, {Dolag}, {Hoffmann}, {Moster}, {Steinwandel}, \& {Zhang}}]{karademir:2019}
{Karademir}, G.~S., {Remus}, R.-S., {Burkert}, A., {et~al.} 2019, \mnras, 487, 318

\bibitem[{{Khoperskov} {et~al.}(2025){Khoperskov}, {Steinmetz}, {Haywood}, {van de Ven}, {Krajnovi{\'c}}, {Ratcliffe}, {Minchev}, {Di Matteo}, {Kacharov}, {Marques}, \& et~al.}]{khoperskov:2025}
{Khoperskov}, S., {Steinmetz}, M., {Haywood}, M., {et~al.} 2025, \aap, 700, A89

\bibitem[{{Kimmig} {et~al.}(2025){Kimmig}, {Remus}, {Seidel}, {Valenzuela}, {Dolag}, \& {Burkert}}]{kimmig:2025a}
{Kimmig}, L.~C., {Remus}, R.-S., {Seidel}, B., {et~al.} 2025, \apj, 979, 15

\bibitem[{{Kimmig} {et~al.}(2026){Kimmig}, {van de Sande}, {Remus}, {Dolag}, {Davies}, \& {Fisher}}]{kimmig:2026}
{Kimmig}, L.~C., {van de Sande}, J., {Remus}, R.-S., {et~al.} 2026, arXiv e-prints, arXiv:2605.02997

\bibitem[{{Komatsu} {et~al.}(2011){Komatsu}, {Smith}, {Dunkley}, {Bennett}, {Gold}, {Hinshaw}, {Jarosik}, {Larson}, {Nolta}, {Page}, {Spergel}, {Halpern}, {Hill}, {Kogut}, {Limon}, {Meyer}, {Odegard}, {Tucker}, {Weiland}, {Wollack}, \& {Wright}}]{komatsu:2011}
{Komatsu}, E., {Smith}, K.~M., {Dunkley}, J., {et~al.} 2011, \apjs, 192, 18

\bibitem[{{Kormendy} \& {Ho}(2013)}]{kormendy:2013}
{Kormendy}, J. \& {Ho}, L.~C. 2013, \araa, 51, 511

\bibitem[{{Kudritzki} {et~al.}(2021){Kudritzki}, {Teklu}, {Schulze}, {Remus}, {Dolag}, {Burkert}, \& {Zahid}}]{kudritzki:2021}
{Kudritzki}, R.-P., {Teklu}, A.~F., {Schulze}, F., {et~al.} 2021, \apj, 910, 87

\bibitem[{{Kudritzki} {et~al.}(2012){Kudritzki}, {Urbaneja}, {Gazak}, {Bresolin}, {Przybilla}, {Gieren}, \& {Pietrzy{\'n}ski}}]{kudritzki:2012}
{Kudritzki}, R.-P., {Urbaneja}, M.~A., {Gazak}, Z., {et~al.} 2012, \apj, 747, 15

\bibitem[{{Lange} {et~al.}(2015){Lange}, {Driver}, {Robotham}, {Kelvin}, {Graham}, {Alpaslan}, {Andrews}, {Baldry}, {Bamford}, {Bland-Hawthorn}, {Brough}, {Cluver}, {Conselice}, {Davies}, {Haeussler}, {Konstantopoulos}, {Loveday}, {Moffett}, {Norberg}, {Phillipps}, {Taylor}, {L{\'o}pez-S{\'a}nchez}, \& {Wilkins}}]{lange:2015}
{Lange}, R., {Driver}, S.~P., {Robotham}, A. S.~G., {et~al.} 2015, \mnras, 447, 2603

\bibitem[{{Lanz} {et~al.}(2013){Lanz}, {Zezas}, {Brassington}, {Smith}, {Ashby}, {da Cunha}, {Fazio}, {Hayward}, {Hernquist}, \& {Jonsson}}]{lanz:2013}
{Lanz}, L., {Zezas}, A., {Brassington}, N., {et~al.} 2013, \apj, 768, 90

\bibitem[{{Leslie} {et~al.}(2020){Leslie}, {Schinnerer}, {Liu}, {Magnelli}, {Algera}, {Karim}, {Davidzon}, {Gozaliasl}, {Jim{\'e}nez-Andrade}, {Lang}, {Sargent}, {Novak}, {Groves}, {Smol{\v{c}}i{\'c}}, {Zamorani}, {Vaccari}, {Battisti}, {Vardoulaki}, {Peng}, \& {Kartaltepe}}]{leslie:2020}
{Leslie}, S.~K., {Schinnerer}, E., {Liu}, D., {et~al.} 2020, \apj, 899, 58

\bibitem[{{Lian} {et~al.}(2024){Lian}, {Zasowski}, {Chen}, {Imig}, {Wang}, {Boardman}, \& {Liu}}]{lian:2024}
{Lian}, J., {Zasowski}, G., {Chen}, B., {et~al.} 2024, Nature Astronomy, 8, 1302

\bibitem[{{Lilly} {et~al.}(2013){Lilly}, {Carollo}, {Pipino}, {Renzini}, \& {Peng}}]{lilly:2013}
{Lilly}, S.~J., {Carollo}, C.~M., {Pipino}, A., {Renzini}, A., \& {Peng}, Y. 2013, \apj, 772, 119

\bibitem[{{McDermid} {et~al.}(2015){McDermid}, {Alatalo}, {Blitz}, {Bournaud}, {Bureau}, {Cappellari}, {Crocker}, {Davies}, {Davis}, {de Zeeuw}, {Duc}, {Emsellem}, {Khochfar}, {Krajnovi{\'c}}, {Kuntschner}, {Morganti}, {Naab}, {Oosterloo}, {Sarzi}, {Scott}, {Serra}, {Weijmans}, \& {Young}}]{mcdermid:2015}
{McDermid}, R.~M., {Alatalo}, K., {Blitz}, L., {et~al.} 2015, \mnras, 448, 3484

\bibitem[{{Mu{\~n}oz L{\'o}pez} {et~al.}(2025){Mu{\~n}oz L{\'o}pez}, {Krajnovi{\'c}}, {Epinat}, {Urrutia}, {Pessa}, {Contini}, {Nanayakkara}, {Pharo}, {Gon{\c{c}}alves}, {Thi Thai}, \& {Bouch{\'e}}}]{munozlopez:2025}
{Mu{\~n}oz L{\'o}pez}, C., {Krajnovi{\'c}}, D., {Epinat}, B., {et~al.} 2025, \aap, 702, A146

\bibitem[{{Naab} {et~al.}(2009){Naab}, {Johansson}, \& {Ostriker}}]{naab:2009}
{Naab}, T., {Johansson}, P.~H., \& {Ostriker}, J.~P. 2009, \apjl, 699, L178

\bibitem[{{Noeske} {et~al.}(2007){Noeske}, {Weiner}, {Faber}, {Papovich}, {Koo}, {Somerville}, {Bundy}, {Conselice}, {Newman}, {Schiminovich}, \& et~al.}]{noeske:2007}
{Noeske}, K.~G., {Weiner}, B.~J., {Faber}, S.~M., {et~al.} 2007, \apjl, 660, L43

\bibitem[{Obreschkow \& Glazebrook(2014)}]{obreschkow:2014}
Obreschkow, D. \& Glazebrook, K. 2014, \apj, 784, 26

\bibitem[{{Pearson} {et~al.}(2018){Pearson}, {Wang}, {Hurley}, {Ma{\l}ek}, {Buat}, {Burgarella}, {Farrah}, {Oliver}, {Smith}, \& {van der Tak}}]{pearson:2018}
{Pearson}, W.~J., {Wang}, L., {Hurley}, P.~D., {et~al.} 2018, \aap, 615, A146

\bibitem[{{Poggianti} {et~al.}(1999){Poggianti}, {Smail}, {Dressler}, {Couch}, {Barger}, {Butcher}, {Ellis}, \& {Oemler}}]{poggianti:1999}
{Poggianti}, B.~M., {Smail}, I., {Dressler}, A., {et~al.} 1999, \apj, 518, 576

\bibitem[{{Popesso} {et~al.}(2023){Popesso}, {Concas}, {Cresci}, {Belli}, {Rodighiero}, {Inami}, {Dickinson}, {Ilbert}, {Pannella}, \& {Elbaz}}]{popesso:2023}
{Popesso}, P., {Concas}, A., {Cresci}, G., {et~al.} 2023, \mnras, 519, 1526

\bibitem[{{Popesso} {et~al.}(2019){Popesso}, {Morselli}, {Concas}, {Schreiber}, {Rodighiero}, {Cresci}, {Belli}, {Ilbert}, {Erfanianfar}, {Mancini}, {Inami}, {Dickinson}, {Pannella}, \& {Elbaz}}]{popesso:2019}
{Popesso}, P., {Morselli}, L., {Concas}, A., {et~al.} 2019, \mnras, 490, 5285

\bibitem[{{Rahmani} {et~al.}(2016){Rahmani}, {Lianou}, \& {Barmby}}]{rahmani:2016}
{Rahmani}, S., {Lianou}, S., \& {Barmby}, P. 2016, \mnras, 456, 4128

\bibitem[{{Remus} {et~al.}(2017){Remus}, {Dolag}, {Naab}, {Burkert}, {Hirschmann}, {Hoffmann}, \& {Johansson}}]{remus:2017}
{Remus}, R.-S., {Dolag}, K., {Naab}, T., {et~al.} 2017, \mnras, 464, 3742

\bibitem[{{Remus} \& {Forbes}(2022)}]{remus:2022}
{Remus}, R.-S. \& {Forbes}, D.~A. 2022, \apj, 935, 37

\bibitem[{{Remus} \& {Kimmig}(2025)}]{remus:2025}
{Remus}, R.-S. \& {Kimmig}, L.~C. 2025, \apj, 982, 30

\bibitem[{{Romanowsky} \& {Fall}(2012)}]{romanowsky:2012}
{Romanowsky}, A.~J. \& {Fall}, S.~M. 2012, \apjs, 203, 17

\bibitem[{{Santini} {et~al.}(2017){Santini}, {Fontana}, {Castellano}, {Di Criscienzo}, {Merlin}, {Amorin}, {Cullen}, {Daddi}, {Dickinson}, {Dunlop}, {Grazian}, {Lamastra}, {McLure}, {Micha{\l}owski}, {Pentericci}, \& {Shu}}]{santini:2017}
{Santini}, P., {Fontana}, A., {Castellano}, M., {et~al.} 2017, \apj, 847, 76

\bibitem[{{Savelli} {et~al.}(2025){Savelli}, {Speagle}, {Mackereth}, {Murray}, \& {Iyer}}]{savelli:2025}
{Savelli}, A.~M., {Speagle}, J.~S., {Mackereth}, J.~T., {Murray}, N., \& {Iyer}, K.~G. 2025, \apj, 984, 195

\bibitem[{{Schulze} {et~al.}(2018){Schulze}, {Remus}, {Dolag}, {Burkert}, {Emsellem}, \& {van de Ven}}]{schulze:2018}
{Schulze}, F., {Remus}, R.-S., {Dolag}, K., {et~al.} 2018, \mnras, 480, 4636

\bibitem[{{Snaith} {et~al.}(2015){Snaith}, {Haywood}, {Di Matteo}, {Lehnert}, {Combes}, {Katz}, \& {G{\'o}mez}}]{snaith:2015}
{Snaith}, O., {Haywood}, M., {Di Matteo}, P., {et~al.} 2015, \aap, 578, A87

\bibitem[{{Sotillo-Ramos} {et~al.}(2022){Sotillo-Ramos}, {Pillepich}, {Donnari}, {Nelson}, {Eisert}, {Rodriguez-Gomez}, {Joshi}, {Vogelsberger}, \& {Hernquist}}]{sotillo:2022}
{Sotillo-Ramos}, D., {Pillepich}, A., {Donnari}, M., {et~al.} 2022, \mnras, 516, 5404

\bibitem[{{Springel}(2005)}]{springel:2005a}
{Springel}, V. 2005, \mnras, 364, 1105

\bibitem[{{Springel} {et~al.}(2001){Springel}, {White}, {Tormen}, \& {Kauffmann}}]{springel:2001}
{Springel}, V., {White}, S.~D.~M., {Tormen}, G., \& {Kauffmann}, G. 2001, \mnras, 328, 726

\bibitem[{{Tan} {et~al.}(2024){Tan}, {Muzzin}, {Sarrouh}, {Antwi-Danso}, {Sok}, {Jagga}, {Abraham}, {Asada}, {Desprez}, {Iyer}, {Martis}, {M{\'e}rida}, {Mowla}, {Noirot}, {Omori}, {Sawicki}, {Tripodi}, \& {Willott}}]{tan:2024}
{Tan}, V. Y.~Y., {Muzzin}, A., {Sarrouh}, G. T.~E., {et~al.} 2024, arXiv e-prints, arXiv:2412.07829

\bibitem[{{Teklu} {et~al.}(2023){Teklu}, {Kudritzki}, {Dolag}, {Remus}, \& {Kimmig}}]{teklu:2023}
{Teklu}, A., {Kudritzki}, R.-P., {Dolag}, K., {Remus}, R.-S., \& {Kimmig}, L. 2023, \apj, 954, 182

\bibitem[{{Teklu} {et~al.}(2015){Teklu}, {Remus}, {Dolag}, {Beck}, {Burkert}, {Schmidt}, {Schulze}, \& {Steinborn}}]{teklu:2015}
{Teklu}, A.~F., {Remus}, R.-S., {Dolag}, K., {et~al.} 2015, \apj, 812, 29

\bibitem[{{Teklu} {et~al.}(2017){Teklu}, {Remus}, {Dolag}, \& {Burkert}}]{teklu:2017}
{Teklu}, A.~F., {Remus}, R.-S., {Dolag}, K., \& {Burkert}, A. 2017, \mnras, 472, 4769

\bibitem[{{Tremonti} {et~al.}(2004){Tremonti}, {Heckman}, {Kauffmann}, {Brinchmann}, {Charlot}, {White}, {Seibert}, {Peng}, {Schlegel}, {Uomoto}, {Fukugita}, \& {Brinkmann}}]{tremonti:2004}
{Tremonti}, C.~A., {Heckman}, T.~M., {Kauffmann}, G., {et~al.} 2004, The Astrophysical Journal, 613, 898

\bibitem[{{Valentini} \& {Dolag}(2025)}]{valentini:2025}
{Valentini}, M. \& {Dolag}, K. 2025, arXiv e-prints, arXiv:2502.06954

\bibitem[{{Valenzuela} {et~al.}(2024){Valenzuela}, {Remus}, {Dolag}, \& {Seidel}}]{valenzuela:2024}
{Valenzuela}, L.~M., {Remus}, R.-S., {Dolag}, K., \& {Seidel}, B.~A. 2024, \aap, 690, A206

\bibitem[{{van de Sande} {et~al.}(2024){van de Sande}, {Fraser-McKelvie}, {Fisher}, {Martig}, {Hayden}, \& {Geckos Survey Collaboration}}]{vandesande:2024}
{van de Sande}, J., {Fraser-McKelvie}, A., {Fisher}, D.~B., {et~al.} 2024, in IAU Symposium, Vol. 377, Early Disk-Galaxy Formation from JWST to the Milky Way, ed. F.~{Tabatabaei}, B.~{Barbuy}, \& Y.-S. {Ting}, 27--33

\bibitem[{{van de Sande} {et~al.}(2019{\natexlab{a}}){van de Sande}, {Lagos}, {Welker}, {Bland-Hawthorn}, {Schulze}, {Remus}, {Bah{\'e}}, {Brough}, {Bryant}, {Cortese}, {Croom}, {Devriendt}, {Dubois}, {Goodwin}, {Konstantopoulos}, {Lawrence}, {Medling}, {Pichon}, {Richards}, {Sanchez}, {Scott}, \& {Sweet}}]{vdsande:2019}
{van de Sande}, J., {Lagos}, C. D.~P., {Welker}, C., {et~al.} 2019{\natexlab{a}}, \mnras, 484, 869

\bibitem[{{van de Sande} {et~al.}(2019{\natexlab{b}}){van de Sande}, {Lagos}, {Welker}, {Bland-Hawthorn}, {Schulze}, {Remus}, {Bah{\'e}}, {Brough}, {Bryant}, {Cortese}, \& et~al.}]{vandesande:2019}
{van de Sande}, J., {Lagos}, C. D.~P., {Welker}, C., {et~al.} 2019{\natexlab{b}}, \mnras, 484, 869

\bibitem[{{van der Wel} {et~al.}(2014){van der Wel}, {Franx}, {van Dokkum}, {Skelton}, {Momcheva}, {Whitaker}, {Brammer}, {Bell}, {Rix}, {Wuyts}, {Ferguson}, {Holden}, {Barro}, {Koekemoer}, {Chang}, {McGrath}, {H{\"a}ussler}, {Dekel}, {Behroozi}, {Fumagalli}, {Leja}, {Lundgren}, {Maseda}, {Nelson}, {Wake}, {Patel}, {Labb{\'e}}, {Faber}, {Grogin}, \& {Kocevski}}]{vanderwel:2014}
{van der Wel}, A., {Franx}, M., {van Dokkum}, P.~G., {et~al.} 2014, \apj, 788, 28

\bibitem[{{van der Wel} {et~al.}(2024){van der Wel}, {Martorano}, {H{\"a}u{\ss}ler}, {Nedkova}, {Miller}, {Brammer}, {van de Ven}, {Leja}, {Bezanson}, {Muzzin}, {Marchesini}, {de Graaff}, {Nelson}, {Kriek}, {Bell}, \& {Franx}}]{vanderwel:2024}
{van der Wel}, A., {Martorano}, M., {H{\"a}u{\ss}ler}, B., {et~al.} 2024, \apj, 960, 53

\bibitem[{{van Dokkum} {et~al.}(2013){van Dokkum}, {Leja}, {Nelson}, {Patel}, {Skelton}, {Momcheva}, {Brammer}, {Whitaker}, {Lundgren}, {Fumagalli}, {Conroy}, {F{\"o}rster Schreiber}, {Franx}, {Kriek}, {Labb{\'e}}, {Marchesini}, {Rix}, {van der Wel}, \& {Wuyts}}]{vandokkum:2013}
{van Dokkum}, P.~G., {Leja}, J., {Nelson}, E.~J., {et~al.} 2013, \apjl, 771, L35

\bibitem[{{Vogelsberger} {et~al.}(2020){Vogelsberger}, {Marinacci}, {Torrey}, \& {Puchwein}}]{vogelsberger:2020}
{Vogelsberger}, M., {Marinacci}, F., {Torrey}, P., \& {Puchwein}, E. 2020, Nature Reviews Physics, 2, 42

\bibitem[{{Wang} {et~al.}(2024){Wang}, {Sharma}, {Hayden}, {van de Sande}, {Bland-Hawthorn}, {Vaughan}, {Martig}, \& {Pinna}}]{wangzixian:2024}
{Wang}, Z., {Sharma}, S., {Hayden}, M.~R., {et~al.} 2024, \mnras, 534, 1175

\bibitem[{{Williams} {et~al.}(2017){Williams}, {Dolphin}, {Dalcanton}, {Weisz}, {Bell}, {Lewis}, {Rosenfield}, {Choi}, {Skillman}, \& {Monachesi}}]{williams:2017}
{Williams}, B.~F., {Dolphin}, A.~E., {Dalcanton}, J.~J., {et~al.} 2017, \apj, 846, 145

\bibitem[{{Xiang} \& {Rix}(2022)}]{xiang:2022}
{Xiang}, M. \& {Rix}, H.-W. 2022, \nat, 603, 599

\bibitem[{{Xiang} {et~al.}(2025){Xiang}, {Rix}, {Yang}, {Liu}, {Huang}, \& {Frankel}}]{xiang:2025}
{Xiang}, M., {Rix}, H.-W., {Yang}, H., {et~al.} 2025, Nature Astronomy, 9, 101

\bibitem[{{Yin} {et~al.}(2009){Yin}, {Hou}, {Prantzos}, {Boissier}, {Chang}, {Shen}, \& {Zhang}}]{yin:2009}
{Yin}, J., {Hou}, J.~L., {Prantzos}, N., {et~al.} 2009, \aap, 505, 497

\end{thebibliography}
\bibliographystyle{aa}

\begin{appendix}\label{app}

\section{Assembly histories}\label{sec:A_assembly}

\begin{figure*}
	\centering
    \includegraphics[width=.29\textwidth]{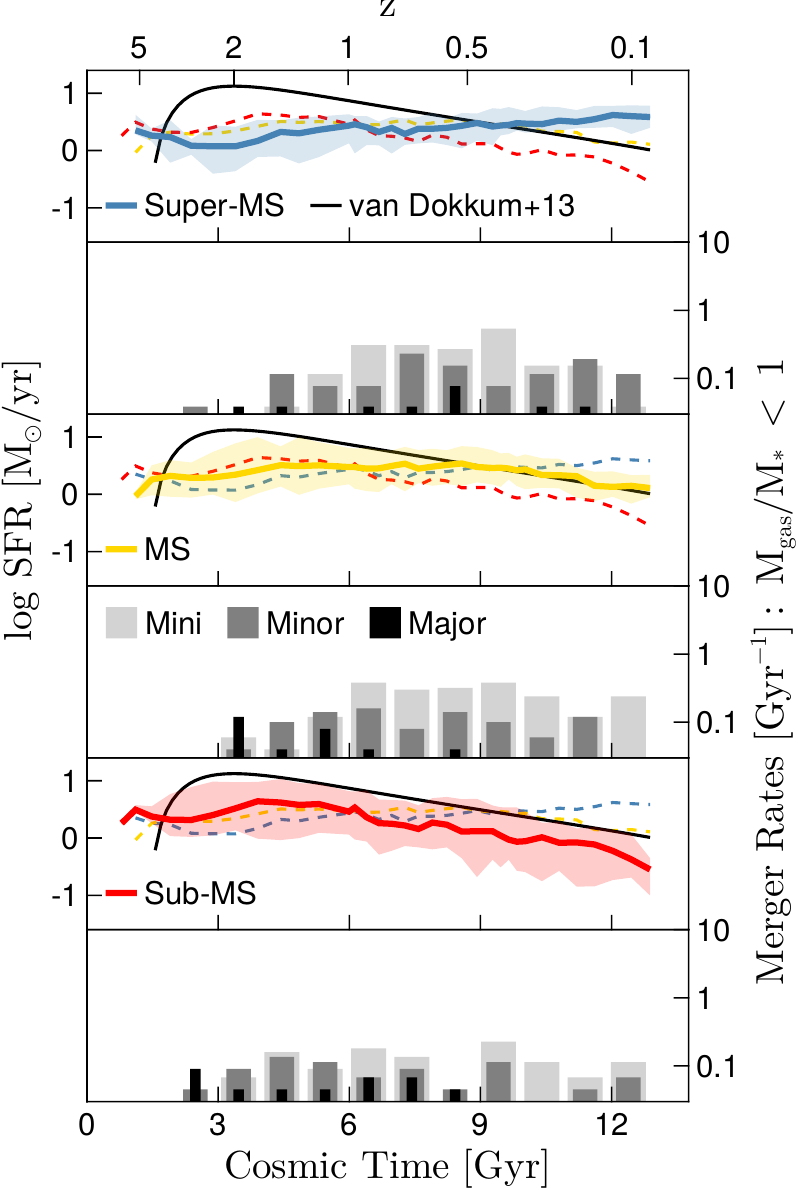}
    \includegraphics[width=.29\textwidth]{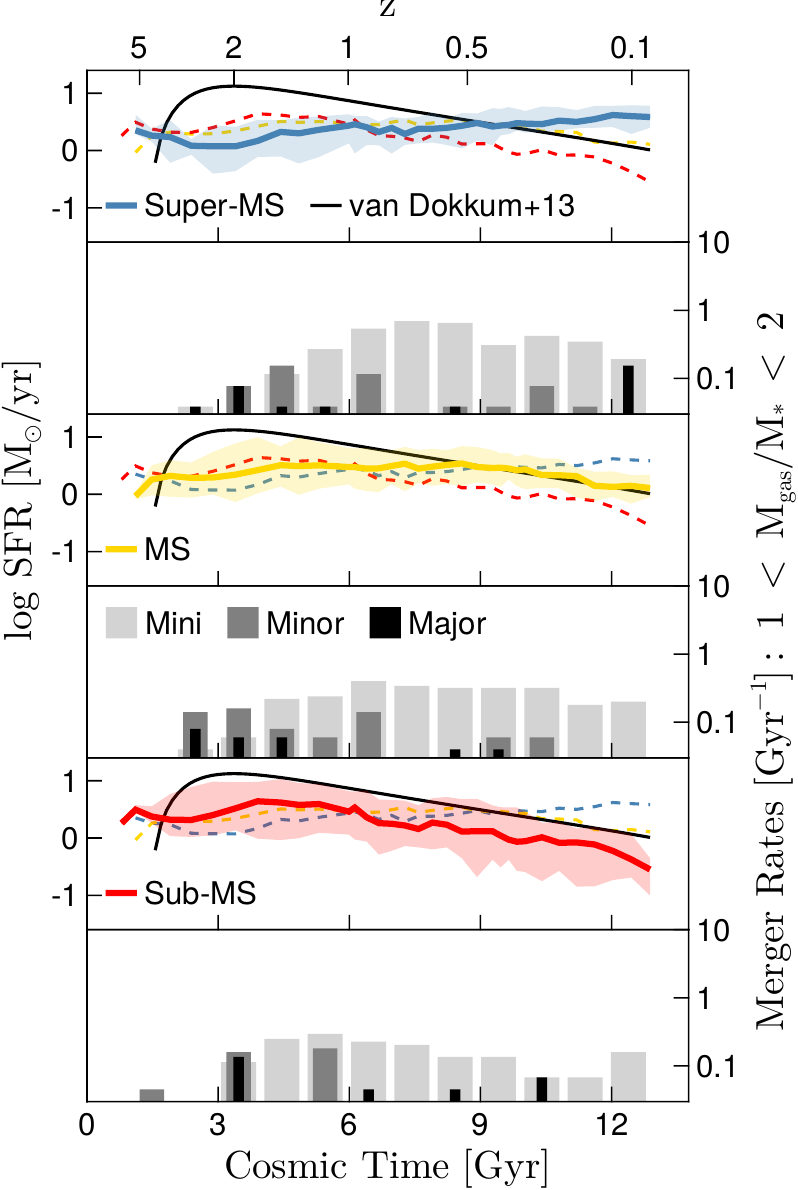}
    \includegraphics[width=.29\textwidth]{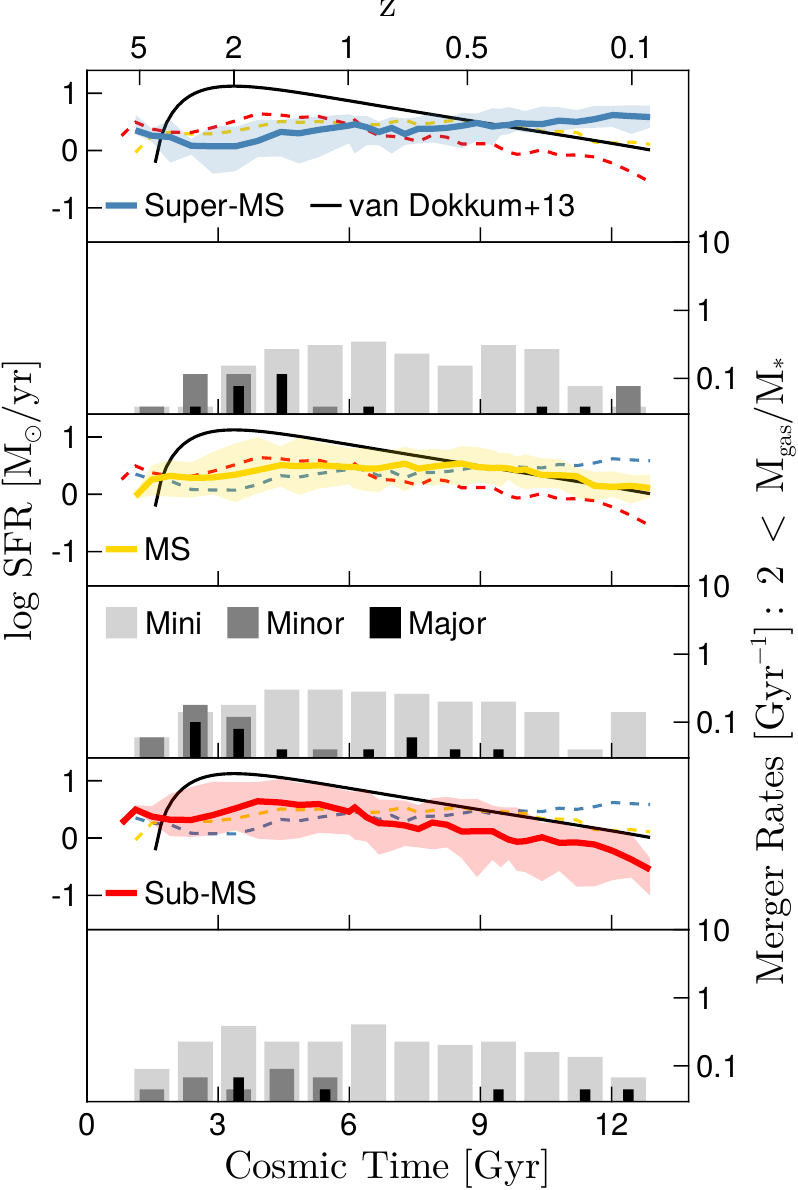}
    \includegraphics[width=.29\textwidth]{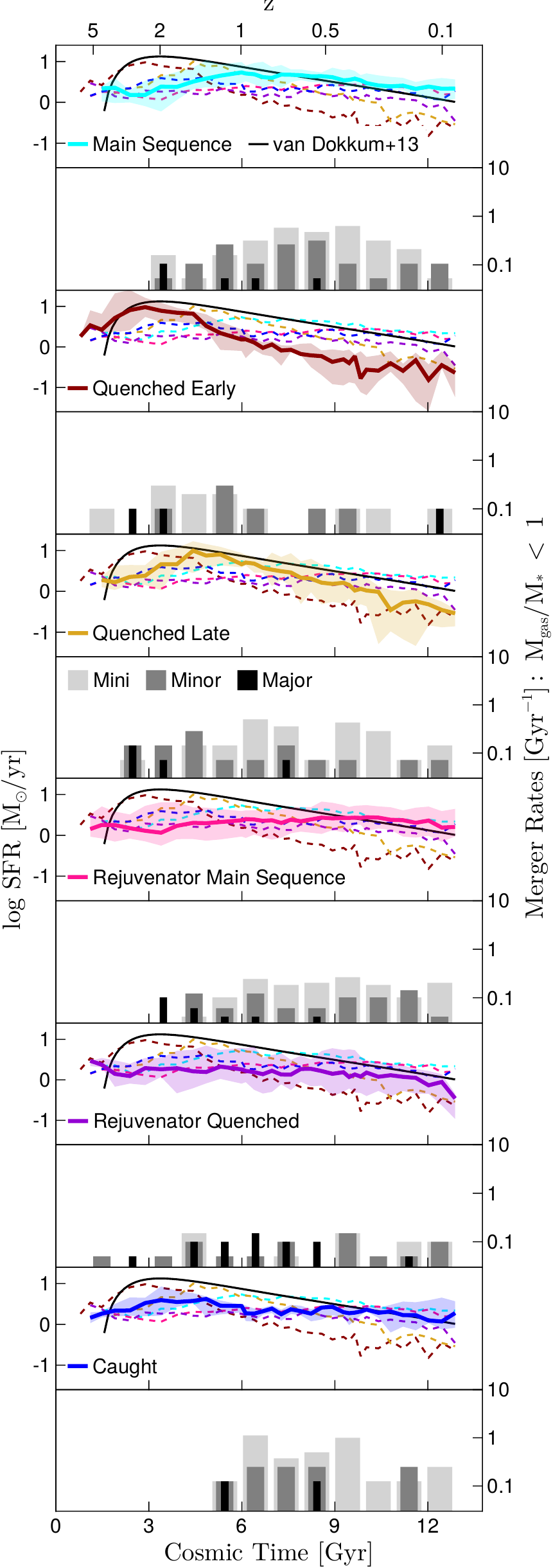}
    \includegraphics[width=.29\textwidth]{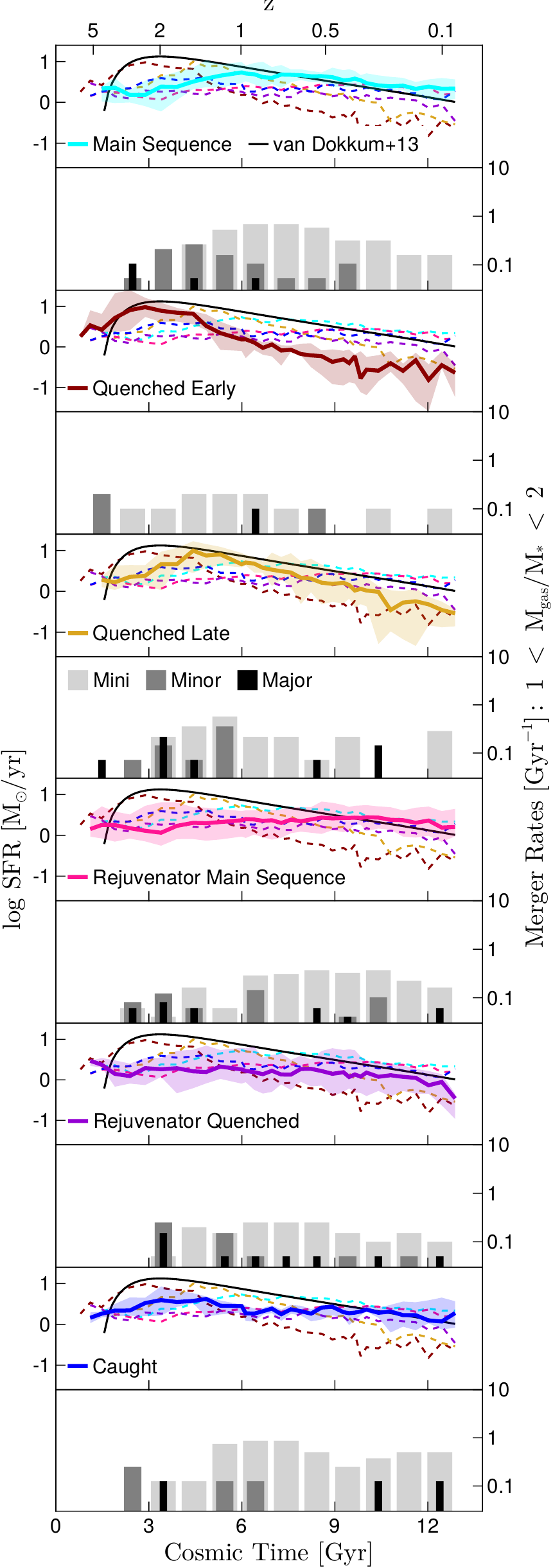}
    \includegraphics[width=.29\textwidth]{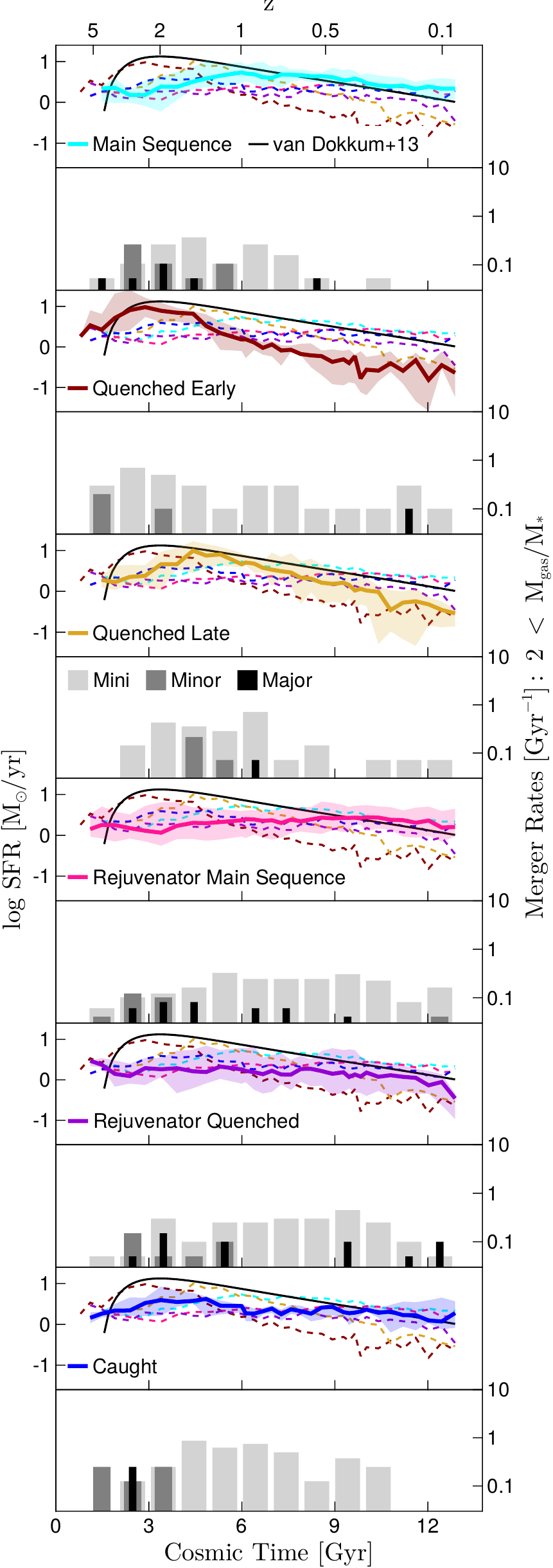}
	\caption{
        Differentiation of \autoref{fig:SFR_vs_tc_GECKOSclasses} and \autoref{fig:SFR_vs_tc_SFHclasses} with respect to gas-poor mergers (left-hand figures), medium gas-rich mergers (centre figures), and gas-rich mergers (right-hand figures).
        The figures at the top use the $\Delta\txt{MS}(z=0)$ classification, while the lower figures use the in-situ SFH classification scheme.
	}
    \label{fig:SFH_mergers}
\end{figure*}

In \autoref{sec:assembly}, we point out the impact of mergers on the different characteristic evolution pathways. 
While we differentiate between major, minor and mini mergers according to their relative stellar masses, we also consider the gas mass of each infalling merger.
We define the merger gas fraction as $r=M_\txt{g} / M_*$ and group by gas-poor mergers with $r < 1$, medium gas-rich mergers with $1 \leq r < 2$ and wet mergers with $r \geq 2$. This leads to the variation between the panels of \autoref{fig:SFH_mergers}. Similar to \autoref{fig:SFR_vs_tc_GECKOSclasses} and \autoref{fig:SFR_vs_tc_SFHclasses} we display the in-situ SFHs and average merger rates of each class.
The split by merger gas fraction does not change the previous picture. 
Sub-MS galaxies (red) have overall lower merger accretion rates. Their size evolution along the minor-merger-driven size--mass slope \citep[][]{naab:2009,vandokkum:2013} must therefore come from the absence of SF-driven growth instead of an excess in merger accretion.
Main-Sequence galaxies (yellow) experienced more mergers around cosmic noon, while their recent mass assembly is characterised by as few mergers as sub-MS galaxies and especially few gas-poor mergers after $z < 0.5$.
Super-MS galaxies (steel blue) evolve predominantly in two stages as their medium-to-gas-rich minor and major mergers occur at cosmic noon and then again after $z < 0.2$. Their gas-poor merger rates generally rise towards lower redshifts.

When grouping by SFHs (lower-row panels) it is striking that MS-evolved galaxies (cyan) do not have any gas-rich mergers (right-hand column panels) after $z \approx 1$ and a quickly declining rate of mini-merger accretion. Their key difference from late-quenched galaxies (orange) appears to lie in the medium gas-rich mergers, as MS-evolved galaxies experienced more minor mergers at cosmic noon, while late-quenched ones had more major mergers.
Caught-type galaxies (blue) are similar to MS-evolved ones with a tendency toward higher accretion rates of gas-rich mini-mergers after cosmic noon. With mass ratios of 10 up to 100, gas-rich mini-mergers are likely comparable to smooth gas accretion, which would explain a constant SFR according to expectations from the "Bathtub" model \citep[e.g.][]{bouche:2010,lilly:2013,burkert:2017}.
The rejuvenating classes (quenched and main sequence) accrete mergers at similar rates throughout cosmic time. Quenched rejuvenators (lilac) experience slightly more gas-poor major mergers at higher redshifts and declining gas-rich mini merger rates towards $z = 0$. Rejuvenated main-sequence galaxies experienced several gas-rich major mergers until $z\approx 1$ and relatively constant gas-rich mini merger rates at higher redshifts and appear more similar to early-quenched galaxies than MS-evolved ones in that.
This may also come from the selection of galaxies with at least $10^{-1.6}\txt{M_\odot}\txt{yr}^{-1}$, indicating that their gas reservoirs have been replenished to some degree, even if not enough to rejuvenate back to the main sequence.

We have compiled the intersections of \autoref{fig:class_agehist} in \autoref{tab:assemblytime}.
The median time between forming $50\%$ and $90\%$ is between $4$ and $4.5$ Gyr for most classes.
Quenched galaxies have noticeably shorter $t_{90}-t_{50}$ timescales, while caught-type galaxies take longer, forming half their final stellar masses by $z\approx 1.2$ and taking almost $5.8$ to reach $t_{90}$.

\begin{table}[]
\centering
\def\arraystretch{1.2}
\begin{tabular}{|*{7}{c|}}
    \hline
         & $z_{50}$& $z_{90}$& $t_{50}$& $t_{90}$& $t_{90}-t_{50}$\\ \hline
Super-MS   & \gradient{0.75} & \gradient{0.15} & \gradient{7.15} & \gradient{11.91} & \gradient{4.77}  \\
MS   & \gradient{1.13} & \gradient{0.28} & \gradient{5.47} & \gradient{10.5} & \gradient{5.02}  \\
Sub-MS   & \gradient{1.47} & \gradient{0.52} & \gradient{4.44} & \gradient{8.56} & \gradient{4.12}  \\ \hline
MS-Evolved   & \gradient{0.85} & \gradient{0.23} & \gradient{6.63} & \gradient{11.01} & \gradient{4.38}  \\
Rejuv. MS   & \gradient{0.85} & \gradient{0.24} & \gradient{6.63} & \gradient{10.88} & \gradient{4.25}  \\
Caught   & \gradient{1.21} & \gradient{0.23} & \gradient{5.22} & \gradient{11.01} & \gradient{5.8}  \\
Rejuv. Quen.   & \gradient{1.21} & \gradient{0.4} & \gradient{5.22} & \gradient{9.47} & \gradient{4.25}  \\
Quen. Late   & \gradient{1.47} & \gradient{0.68} & \gradient{4.44} & \gradient{7.53} & \gradient{3.09}  \\
Quen. Early   & \gradient{1.97} & \gradient{0.82} & \gradient{3.41} & \gradient{6.76} & \gradient{3.35}  \\ \hline
\end{tabular}\medskip
    \caption{
        Median assembly times of final stellar masses for each formation class in redshift ($z_{50}$ \& $z_{90}$) and gigayears ($t_{50}$ \& $t_{90}$).
        The values of redshift and cosmic time correspond to the intersections of gray and coloured lines in \autoref{fig:class_agehist}.
        The right-hand lists the median duration $t_{90}-t_{50}$.
    }
  {\label{tab:assemblytime}}
\end{table}

\section{size--mass evolution scatter}\label{sec:A_masssize}

\begin{figure*}
	\centering
    \includegraphics[width=.99\textwidth]{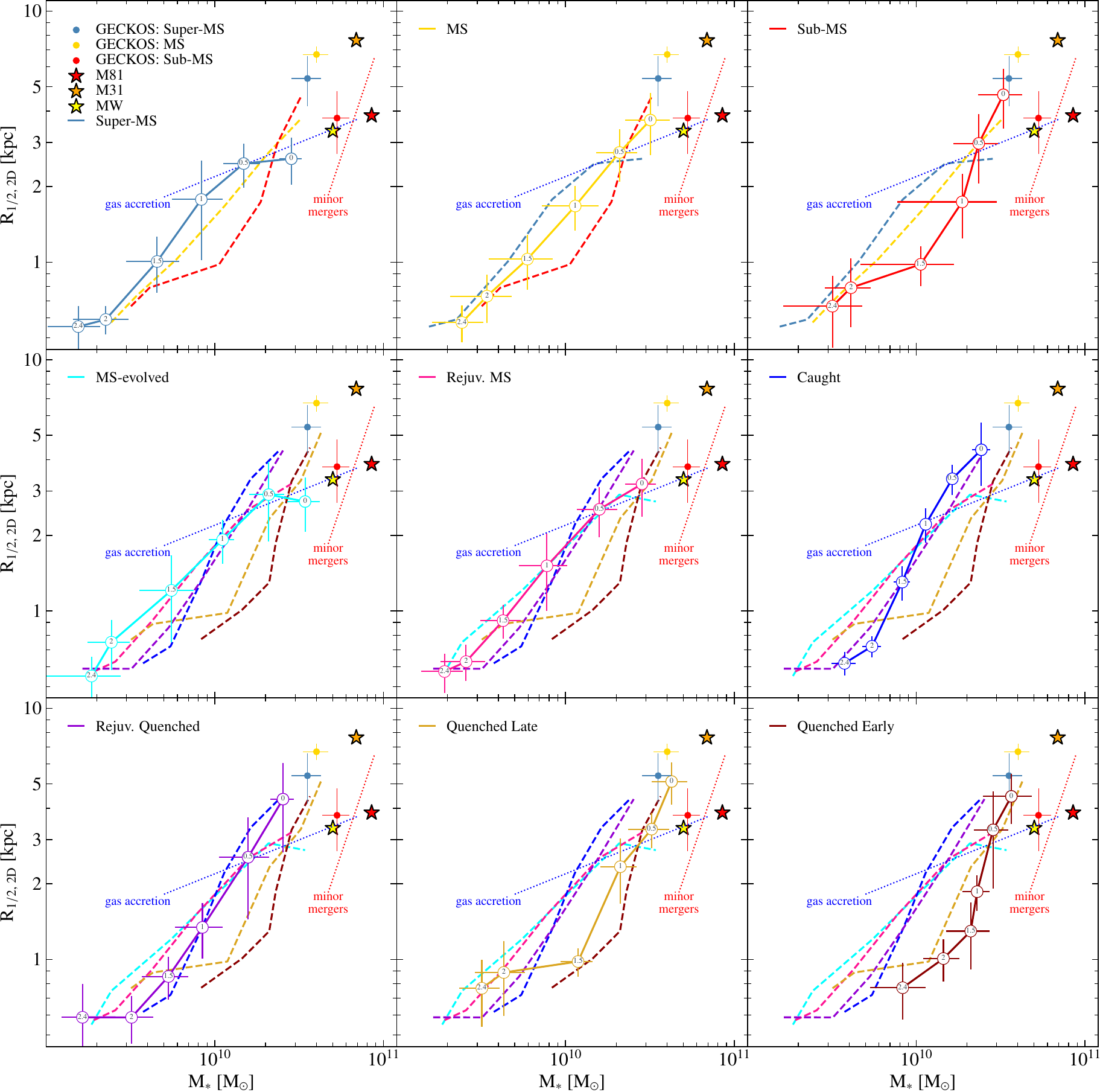}
	\caption{
        Size--mass evolution from \autoref{fig:masssize_evo} with a focus on the 50th-percentile scatter around the median values of each galaxy class.
        The three figures at the top use the $\Delta\txt{MS}(z=0)$ classification ordered from left to right as super-MS, MS and sub-MS.
        The figures in the lower two rows use the in-situ SFH classification scheme with MS-evolved galaxies, rejuvenated MS galaxies, caught-type galaxies, rejuvenating quenched galaxies, late-quenched and early-quenched galaxies.
	}
    \label{fig:masssize_classes}
\end{figure*}

In \autoref{fig:masssize_evo} we show only an overall typical scatter for visibility. To verify the validity of the representative scatter, we show the scatter of each sub-sample at each redshift in \autoref{fig:masssize_classes}.

While the typical scatter in \autoref{fig:masssize_evo} provides a useful reference, the distributions of some values do reveal some noteworthy cases of skewness in the distributions. 
For the super-MS galaxies (steel blue) at redshift $z\approx 0.5$ the scatter is strongly towards lower radii, indicating that the median is also close to an upper limit with a significant number of galaxies close to the sizes of main-sequence galaxies (yellow).
Also, a difference between scatters of MS-evolved galaxies (cyan) and rejuvenating-MS galaxies (pink) emerges at $1.5 \geq z \geq 1$, as MS-evolving galaxies change from scattering towards lower half-mass radii to more extended galaxies. Rejuvenating galaxies display the opposite change in scatter, suggesting a preferred moment of rejuvenation for this sub-sample. While such a collective moment of quenching and rejuvenation appears for quenched rejuvenators (lilac) in \autoref{fig:SFR_vs_tc_SFHclasses} between $1 \geq z \geq 0.5$, it does not become visible for rejuvenating-MS galaxies (pink).

These findings suggest that rejuvenation leads to compaction. The compaction of MS-evolved galaxies (cyan) at $z\approx 0$ shows that even short-term increases in star formation can lead to compaction, not only the longer-term rejuvenation processes used for classification in this work.

\begin{figure*}
	\centering
    \includegraphics[width=.99\textwidth]{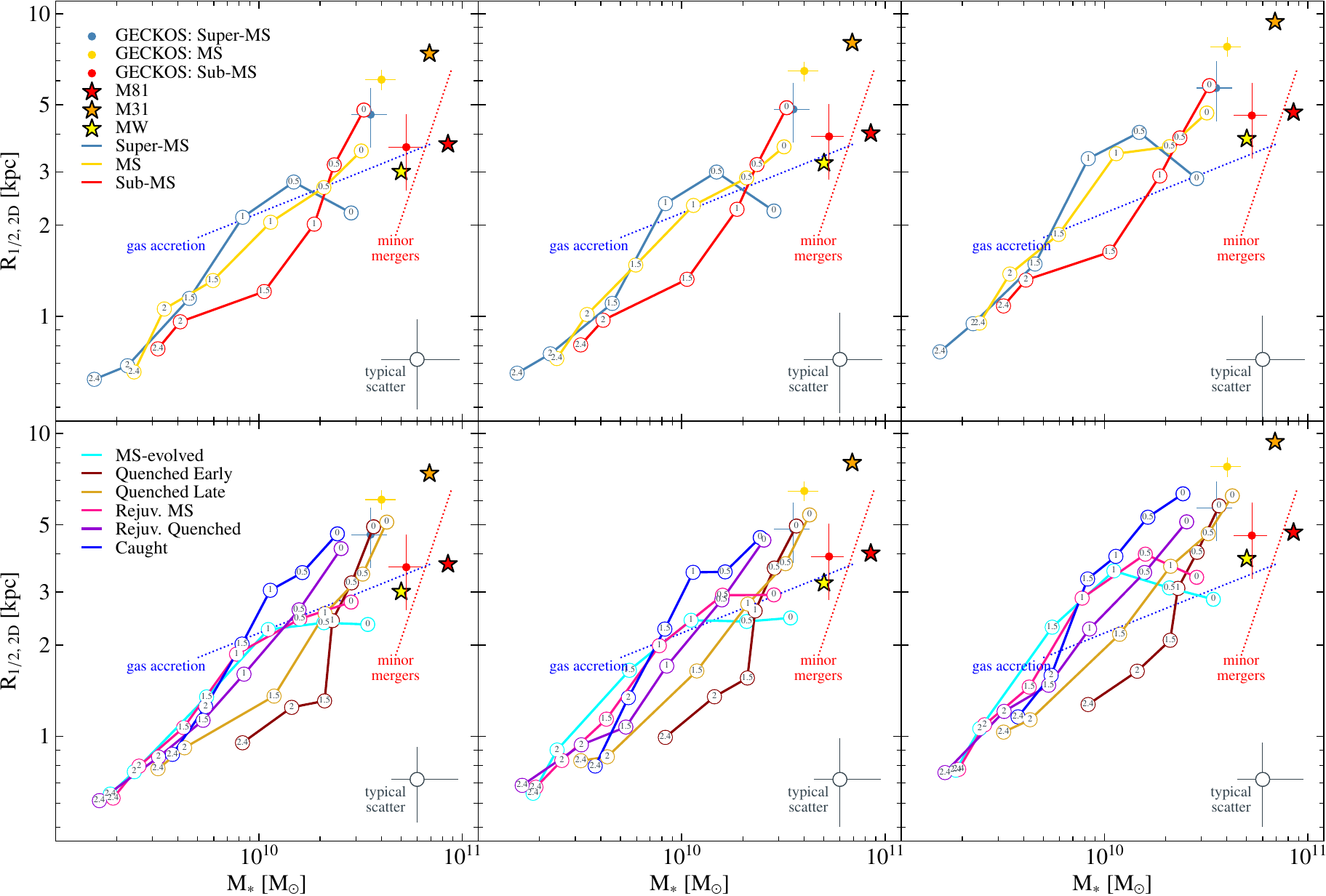}
	\caption{
        size--mass evolution from \autoref{fig:masssize_evo} using half-light instead of half-mass radii and different projections.
        The half-light radii are derived assuming rest-frame r-band observations from the SDSS-\textit{ugriz} filters.
        For the left-hand panels we assume an edge-on projection, for the central panels a random projection (using xy, xz, and yz projections), and for the right-hand panels we assume a face-on point of view.
        The three figures at the top use the $\Delta\txt{MS}(z=0)$ classification ordered from left to right as super-MS, MS and sub-MS.
        The three figures at the bottom use the in-situ SFH classification scheme with MS-evolved galaxies, rejuvenated MS galaxies, caught-type galaxies, rejuvenating quenched galaxies, late-quenched and early-quenched galaxies.
	}
    \label{fig:masssize_projections}
\end{figure*}

A difference between the results from simulations and observations could also arise from systematic differences in determining galaxy sizes, since the conversion between stellar mass and light, as well as projection, changes the calculated size.
Since the \geckos\ survey consists purely of edge-on galaxies, we also need to be aware of how our results translate to their sample.
In \autoref{fig:masssize_evo} we used half-mass radii in random projections by projecting all galaxies along one Cartesian coordinate of the simulation.
For comparison, we show in \autoref{fig:masssize_projections} how luminosity-weighting and different projections change the results.
From earlier work by \citet{vandesande:2019} we expect nearly a one-to-one translation between our luminosity- and mass-weighted values. This is consistent with galaxies on or below the SFMS, but we find significant changes for the starbursting super-MS galaxies.
By using luminosity-weighting star-forming galaxies at $z\approx 0$ appear more compact, especially for super-MS galaxies (steel blue) and MS-evolved galaxies (cyan). The face-on projection (right-hand panels) shows the most distinct compaction towards $z\approx 0$. This projection also generally leads to the largest radii. This is to be expected, since the edge-on view projects the most disk volume along the central line of sight.

We take the light-weighted face-on projection as the best equivalent to the \geckos\ data (van de Sande et al. in prep) as well as for the Milky Way, M31, and M81 \citep{hammer:2007, yin:2009, courteau:2011, gong:2023}. 
To attempt a better direct comparison of the data, we calculate the median $R_\txt{e}$ conversion factors between the face-on light-weighted values and the other projections and mass-weighting in \autoref{fig:masssize_projections} and \autoref{fig:masssize_evo}. We calculate one value each for super-MS galaxies, MS galaxies, and sub-MS galaxies at $z\approx 0$ and apply these to the median \geckos\ values as well as for MW, M31, and M81.
We do not adjust the fit by \citet{vandokkum:2013}, as we focus on the evolution slopes.

\autoref{fig:masssize_projections} does not qualitatively change the results in \autoref{sec:masssizerelation}, but it adds details to the picture as a phase of mass growth with compaction appears for early-quenched (dark red) and rejuvenating-quenched (lilac) galaxies between $2 \geq z \geq 1.5$.

\begin{figure*}
	\centering
    \includegraphics[width=.99\textwidth]{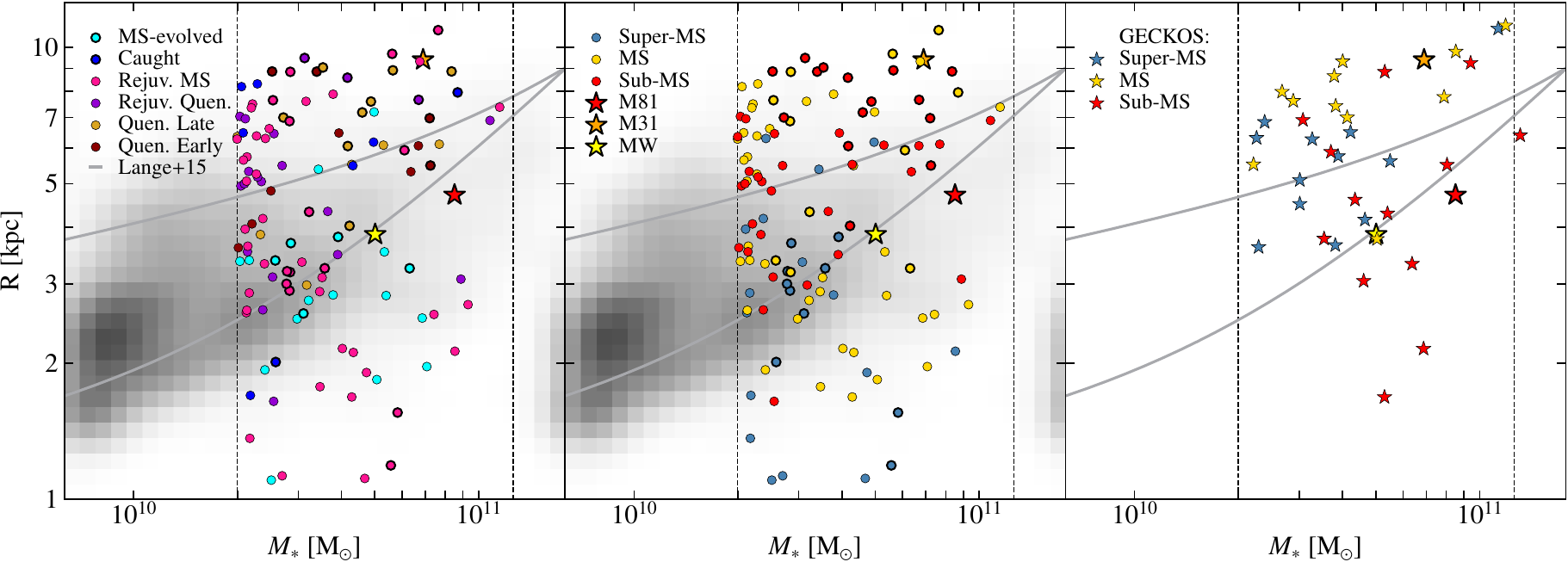}
	\caption{
        Comparison of the size--mass relation between the samples.
        The left-hand and centre panels contain the simulation galaxy samples coloured by their classes according to their SFHs (left) and final position with respect to the SFMS (centre).
        The \geckos\ galaxies are in the right-hand panel and coloured according to their SFMS class as done for the centre panel.
        The Milky Way effective radius (yellow star) are derived from the r-band disk scale lengths \citep[see e.g.,][]{hammer:2007, yin:2009, courteau:2011}.
        The underlying gray-scale heat map depicts the distribution of all galaxies in the simulation.
        The gray lines trace the correlations for disks (upper) and spheroidal galaxies (lower) as found by \citet{lange:2015}.
	}
    \label{fig:sampleMassSize}
\end{figure*}

\section{Scaling relations}\label{sec:A_scalingrelations}

\begin{figure*}
	\centering
    \includegraphics[width=.72\textwidth]{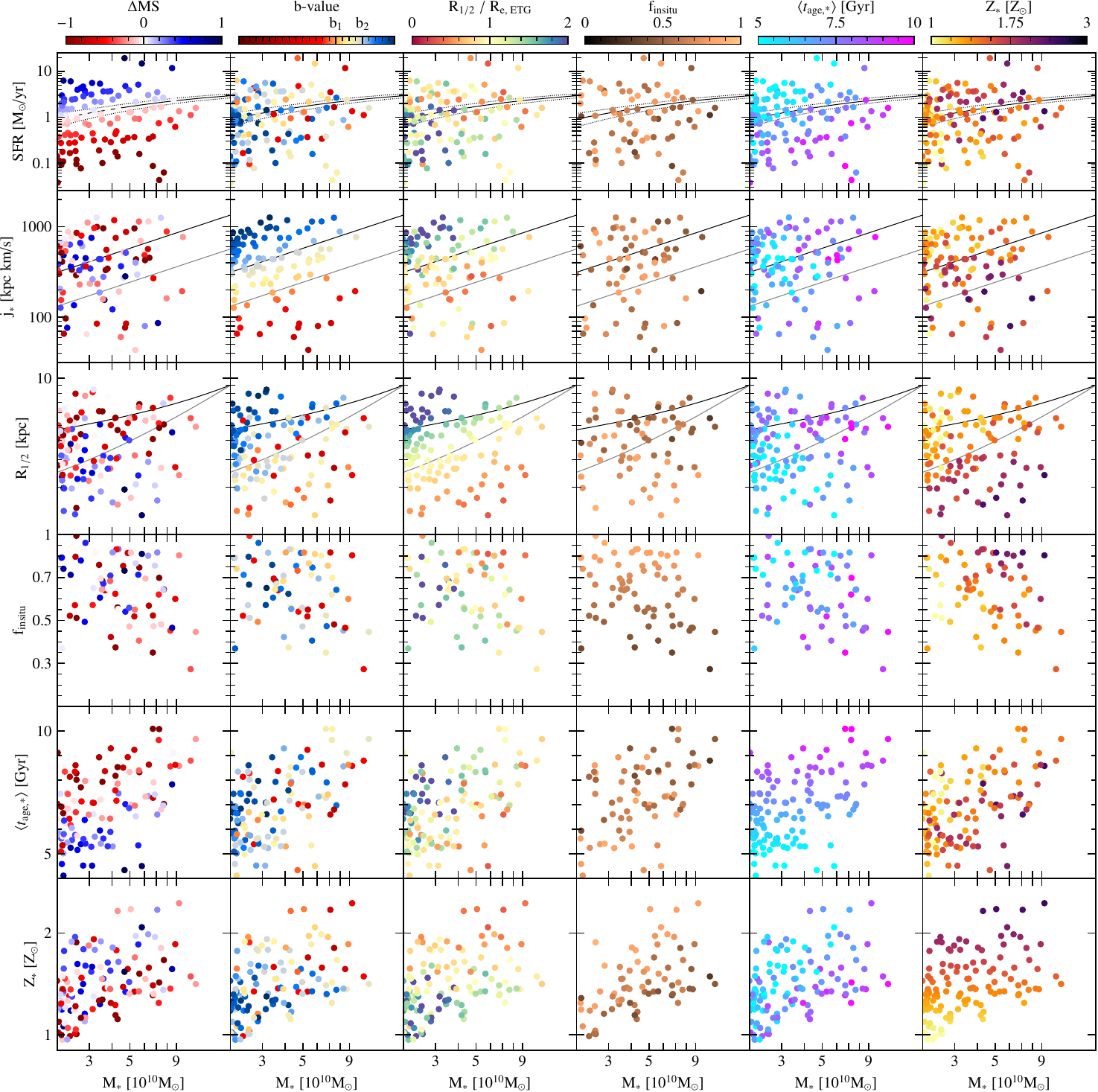}
    \includegraphics[width=.2655\textwidth]{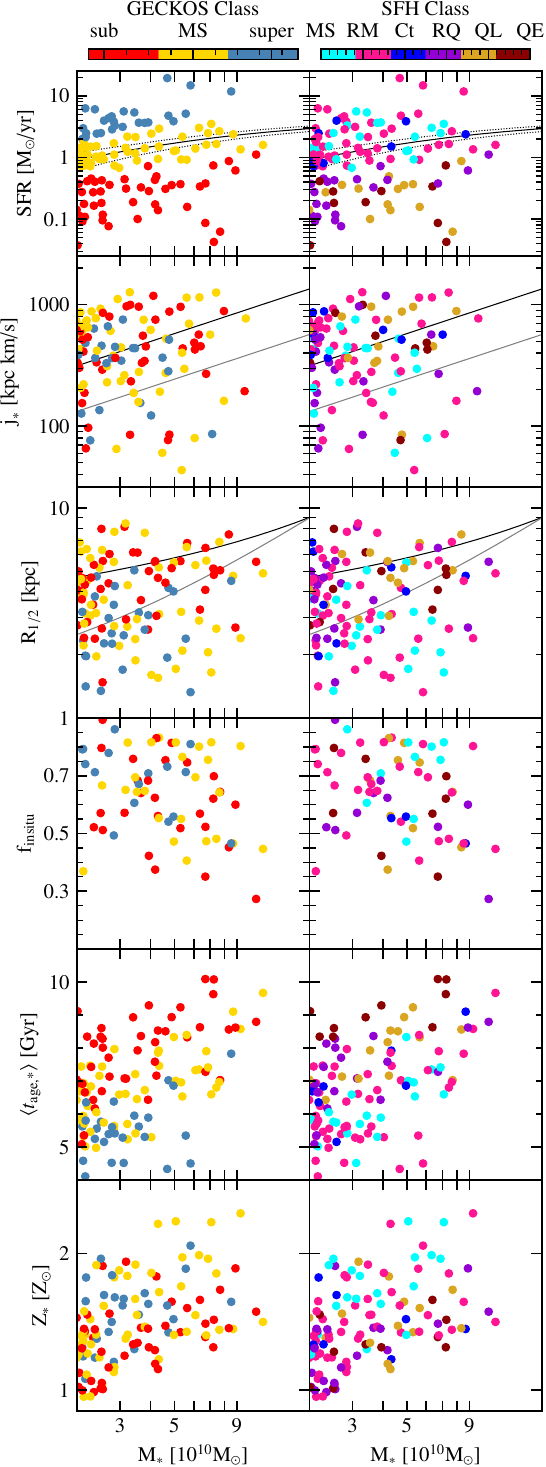}
	\caption{
        Overview of relations of the galaxy sample. The columns differ by colouration according to the absolute y-value or y-offset from expected values depicted by black and gray lines. 
        By definition, the main diagonal panels of the left-hand panel shows consistent colour gradients.
        The relations shown (from top to bottom rows) are the star formation main sequence, $j_\ast$-$M_\ast$ plane, size--mass relation, in-situ fraction, mean mass-weighted stellar age and mean mass-weighted metallicity.
        The colours in the two columns of the right-hand panel are according to the two classification schemes by $\Delta\txt{MS}(z=0)$ and in-situ SFH.
        For comparison, in some panels scaling relations from observations are included: The first row contains the observed star-forming main sequence as used by the \geckos\ survey. The second row contains the lines that distinguish disk galaxies (upper line) and spheroidal galaxies (lower line) from the b-value defined by \citet{teklu:2015} following the observations from \citet{fall:2013} and \citet{romanowsky:2012}. The third row includes the size--mass relations for disks (upper line) and spheroidals (lower line) from the GAMA survey \citep{lange:2015}.
	}
    \label{fig:scaling_relations}
\end{figure*}

To test whether the SFH and position on the $z=0$ SFMS has a direct impact on distributions along other scaling relations, we present the overview provided in \autoref{fig:scaling_relations}.
Here, we show different scaling relations depending on stellar mass. Explicitly, we show along the sub-panel rows from top to bottom SFRs, specific angular momenta, half-mass radii, in situ fractions, mean stellar ages, and mean stellar metallicities.
The columns of the left-hand panel correspond to the rows as they visualise the different properties in colour bars, either depending on the deviation from expected values according to the scaling relations shown in black and gray lines or simply proportional to the property values directly.
Therefore, the main-diagonal sub-panels display perfect colour gradients per construction.
The right-hand panel uses colour-coding according to the two classification schemes, depending on $\Delta\txt{MS}(z=0)$ (left column) and in-situ SFHs highlighting rejuvenation cycles (right column).

The left-hand figure provides an overview of the occupation of the galaxy sample with respect to common galaxy scaling relations, as well as confirmation of expected cross-correlations.
The specific angular momenta are strongly correlated with the half-mass radii, which is expected as a transition from extended disks to more spheroidal galaxies.
Also, the mean stellar ages and current SFRs strongly correlate with the difference between the SFHs, since sub-MS galaxies formed the bulk of their stars before $z=1$ while super-MS have increasing SFRs towards $z=0$.
The overall cross-correlation of mean metallicity with both in-situ fractions and half-mass radii is consistent with the picture of constant star formation enriching the galaxy \citep[e.g.,][]{fortune:2025} and also star formation activity concentrating towards the centres of galaxies.

The colouration by classifications in the right-hand panel reveals few clear cross-correlations with scaling relations.
Especially galaxies with rejuvenation cycles are highly scattered and can not be related to characteristic trends with respect to the scaling relations shown.

\end{appendix}

\label{lastpage}
\end{document}